\documentclass[conference]{IEEEtran}
\IEEEoverridecommandlockouts 

\ifCLASSINFOpdf
\else
\fi

\usepackage{graphicx}

\usepackage{amsmath}
\usepackage{amssymb}
\usepackage{xcolor}
\usepackage{tikz}
\usepackage{algorithm}
\usepackage{algorithmic}
\usepackage{cuted}
\usepackage{afterpage}

\usepackage{tabularx}
\usepackage{array}
\usepackage{booktabs}
\usepackage{ragged2e}
\usepackage{amsthm}
\usepackage{url}
\usepackage{subfig}

\allowdisplaybreaks[2]

\begin{document}

\title{ImCDN: Distributed Lifelong Learning for Cooperative 360$^\circ$ Video Content Delivery Networks%
}
\author{Ning~Wang,~\IEEEmembership{Student Member,~IEEE,}
       Beatriz Lorenzo,~\IEEEmembership{Senior Member,~IEEE,}\\ Sumudu Samarakoon,~\IEEEmembership{Senior Member,~IEEE,} and Bing Liu,~\IEEEmembership{Fellow,~IEEE}.
        
\thanks{This work is partially supported by the US National Science Foundation under Grant CNS-2225427. \textit{(Corresponding author: Beatriz Lorenzo).}}
\thanks{Ning Wang and Beatriz Lorenzo are with the Department
of Electrical and Computer Engineering, University of Massachusetts Amherst, Amherst, MA 01003, USA (e-mail: ninwang@umass.edu; blorenzo@umass.edu).}
\thanks{Sumudu Samarakoon is with the Center for Wireless Communications, University of Oulu, Finland (e-mail: sumudu.samarakoon@oulu.fi).}
\thanks{Bing Liu is with the Department of Computer Science, University of Illinois at Chicago, USA (e-mail: liub@uic.edu).}}

\maketitle

\begin{abstract}
\textcolor{black}{
Immersive $360^{\circ}$ video streaming in content delivery networks
requires joint management of viewport-dependent content, heterogeneous edge
resources, and shared network capacity. 
This paper presents ImCDN, an end-to-end cooperative
content delivery framework that integrates field-of-view (FoV)-aware predictive pushing, edge caching and computation, request association, and adaptive multi-hop routing and bandwidth allocation. A unified content-to-flow formulation captures the coupling between fine-grained content decisions and the resulting push, fetch, and delivery flows competing for shared link capacity. 
We develop an integrated optimization-and-learning approach that
combines tailored optimization methods for content pushing and
request association with decentralized multi-agent learning for
caching, routing, and resource allocation.
As changes in content popularity, viewport demand, and resource availability can degrade learned policies, we develop DDELLA, a distributed lifelong-learning mechanism that enables knowledge retention and reuse among related edge servers while preserving local adaptation.
Moreover, we derive efficient knowledge-basis updates that exploit a diagonal-curvature approximation to decompose the optimization into independent low-dimensional subproblems.
Evaluations using real $360^{\circ}$ head-tracking traces
across three heterogeneous edge communities 
show that ImCDN reduces origin traffic, quality-of-experience (QoE) penalty, and request completion time by up to 62\%, 49\%, and 54\%, respectively, compared with a caching-and-computation baseline using predefined pushing, association, and routing.
In addition, ImCDN consistently reduces origin traffic while achieving comparable or higher edge-assisted hit rates compared with established alternatives for each component.
Under changing workloads, DDELLA adapts to unseen tasks
and recovers when earlier tasks return in 43 episodes,
versus 86 for centralized knowledge sharing, while
remaining competitive with direct warm transfer. 
}
\end{abstract}




\IEEEpeerreviewmaketitle

\section{Introduction}
\label{sec:intro}

Immersive $360^\circ$ video is a representative extended-reality service
with stringent bandwidth, latency, and quality-of-experience (QoE)
requirements. A full spherical panorama in equirectangular projection
requires very high data rates, particularly at 6K--8K resolutions, while a
user observes only the portion of the panorama falling inside the current
field of view (FoV), typically about
$100^\circ\times100^\circ$~\cite{corbillon2017viewport,xu2018gaze}.
Delivering the complete panorama at uniformly high quality therefore
consumes substantial network and edge resources for content that may not be
viewed. Tile-based streaming addresses this mismatch by partitioning each
video segment spatially and prioritizing the tiles that are likely to fall
within the user's viewport~\cite{xie2017360probdash,pang2022towards}.
This structure makes FoV-aware content placement, computation, and delivery
particularly attractive in content delivery networks (CDNs), where cloud
and edge resources can be jointly exploited to reduce origin traffic and
delivery latency.

A substantial body of work has consequently focused on viewport-adaptive tile delivery~\cite{xie2017360probdash,qian2018flare},
head-motion-based predictive streaming~\cite{9069299},
and viewport prediction using video content and viewing
history~\cite{chopra2021parima}. Other approaches selectively
offload challenging prediction tasks to more capable edge
servers under communication constraints~\cite{10716548}.
%
Because spatially varying tile
qualities can affect user perception, recent work has also
developed viewport-aware perceptual models for multi-quality tiled
$360^\circ$ video~\cite{11417929}. While these approaches improve the prediction of viewport
demand, they do not address how to translate such predictions
into coordinated content placement, request association, and
delivery decisions across resource-constrained edge servers
and shared network links.

\textcolor{black}{
Beyond viewport prediction, prior work has investigated
content placement and resource management at the edge. Proactive caching and prefetching determine which content
to store or deliver in advance of user requests~\cite{maniotis2022tile,LI2025111461,10733652},
while learning-based caching adapts content placement
to evolving demand~\cite{Sadeghi2019DRL_CDN}.
For $360^{\circ}$ video, joint caching and transcoding
exploits both storage and computation to improve content
availability and reduce delivery costs~\cite{xiao2022transcoding}.
Jin et al.~\cite{10090453} combine collaborative FoV
prediction with tile-cache optimization to improve
viewport-aware content availability, while
recent work~\cite{11021227} integrates network
optimization and deep reinforcement learning to
coordinate online caching and prefetching.
}
\textcolor{black}{Other works investigate request association
and network delivery. Joint caching and request routing
enable cooperative content retrieval~\cite{10884929},
while resource-aware server selection accounts for
communication delay, bandwidth, and computing
requirements~\cite{10620401}.
For immersive streaming, tile-aware delivery considers
tile priorities, playback deadlines, and FoV prediction
errors~\cite{10740493}.
RECCE~\cite{chilukuri2021recce} jointly learns routing
and transmission scheduling for time-constrained traffic
in multi-hop wireless networks.
}
However, the coupling between content provisioning and network delivery over shared, capacity-constrained links remains insufficiently addressed. For tiled $360^{\circ}$ video, proactive pushing competes with ongoing deliveries for bandwidth, while selecting an edge with better viewport coverage may increase delay over congested paths. Consequently, improving content availability alone does not ensure timely delivery, while network congestion can also affect future content availability. These trade-offs motivate a unified content-to-flow model that couples fine-grained content decisions with push, fetch, and delivery flows over shared network resources

A further challenge arises from non-stationary immersive CDN
workloads, where changes in content popularity, viewport demand,
and resource demand can degrade learned policies. Lifelong
learning can help address this challenge by retaining and
reusing knowledge across tasks. ELLA~\cite{ruvolo2013ella}
represents task models through a shared knowledge basis and
sparse coefficients, while PG-ELLA~\cite{ammar2014pgella}
extends this approach to policy-gradient reinforcement learning.
Deep lifelong learning has also been explored for semantic-aware
content reuse in edge-assisted Metaverse systems~\cite{11396413}.
Scalable lifelong reinforcement learning distributes policy
and knowledge updates across processing units
~\cite{zhan2017scalable}, while CoLLA~\cite{rostami2018colla}
enables decentralized knowledge-basis sharing, primarily
for linear supervised models. 
Nevertheless, existing lifelong-learning approaches do not fully address decentralized knowledge reuse across heterogeneous edge servers while balancing local policy adaptation and knowledge retention under evolving workloads.

Motivated by these challenges, we develop \emph{ImCDN}, an end-to-end cooperative CDN for tiled $360^\circ$ video. Building on our prior work~\cite{ourconf}, the extended framework coordinates content provisioning and multi-hop delivery across heterogeneous edge environments, explicitly capturing the interdependencies among content availability, network congestion, and playback timeliness. We further develop DDELLA to enable decentralized knowledge reuse and retention while supporting local policy adaptation under evolving workloads.

The main contributions of this work are summarized as follows:
\begin{enumerate}

\item We develop a unified content-to-flow model for cooperative
tiled $360^\circ$ video delivery. The model captures content
placement, caching, on-demand computation, and source
selection at the item level, while representing the resulting
push, fetch, and delivery traffic as flows competing for
shared multi-hop network capacity. Heterogeneous edge
servers are organized into communities to support
distributed network control and knowledge sharing.



\item
We formulate four interdependent optimization problems:
FoV-aware content pre-distribution ($\mathbf{P1}$),
edge caching and on-demand computation ($\mathbf{P2}$),
content-aware request association with item-level fallback
($\mathbf{P3}$), and multi-hop routing with adaptive
bandwidth allocation ($\mathbf{P4}$).
We develop an integrated optimization-and-learning
solution that exploits their distinct structures:
per-edge knapsack optimization for $\mathbf{P1}$,
per-request optimization with closed-form fallback
decisions for $\mathbf{P3}$, and multi-agent reinforcement
learning with decentralized execution for the
temporally coupled $\mathbf{P2}$ and $\mathbf{P4}$.

\item
We develop DDELLA, a distributed lifelong-learning
mechanism for edge caching and computation under
non-stationary workloads. DDELLA maintains edge-local
knowledge bases and sparse task representations,
enabling knowledge reuse among related edge servers
while preserving local adaptation. We further derive computationally efficient
knowledge-basis updates that exploit a diagonal-curvature
approximation to decompose the optimization into
independent low-dimensional subproblems.

\item
\textcolor{black}{
ImCDN is evaluated using real $360^\circ$ head-tracking
traces across three heterogeneous edge communities
under varying content catalogs, popularity distributions,
and request rates. 
Compared with a caching-and-computation baseline
using predefined pushing, association, and routing,
ImCDN reduces origin traffic, QoE penalty, and request
completion time by up to $62\%$, $49\%$, and $54\%$,
respectively. Comparisons with established alternatives
further demonstrate lower origin traffic and comparable
or higher edge-assisted hit rates. Under evolving
workloads, DDELLA adapts to unseen tasks and recovers
when earlier tasks return in 43 episodes, compared
with 86 for centralized knowledge sharing, while remaining competitive with direct warm transfer.
}

\end{enumerate}

\section{System Model}
\label{sec:system_model}

\subsection{CDN Architecture and Content Model}
\label{subsec:arch_content}

\begin{figure}[t]
    \centering
    \includegraphics[width=\linewidth]
    {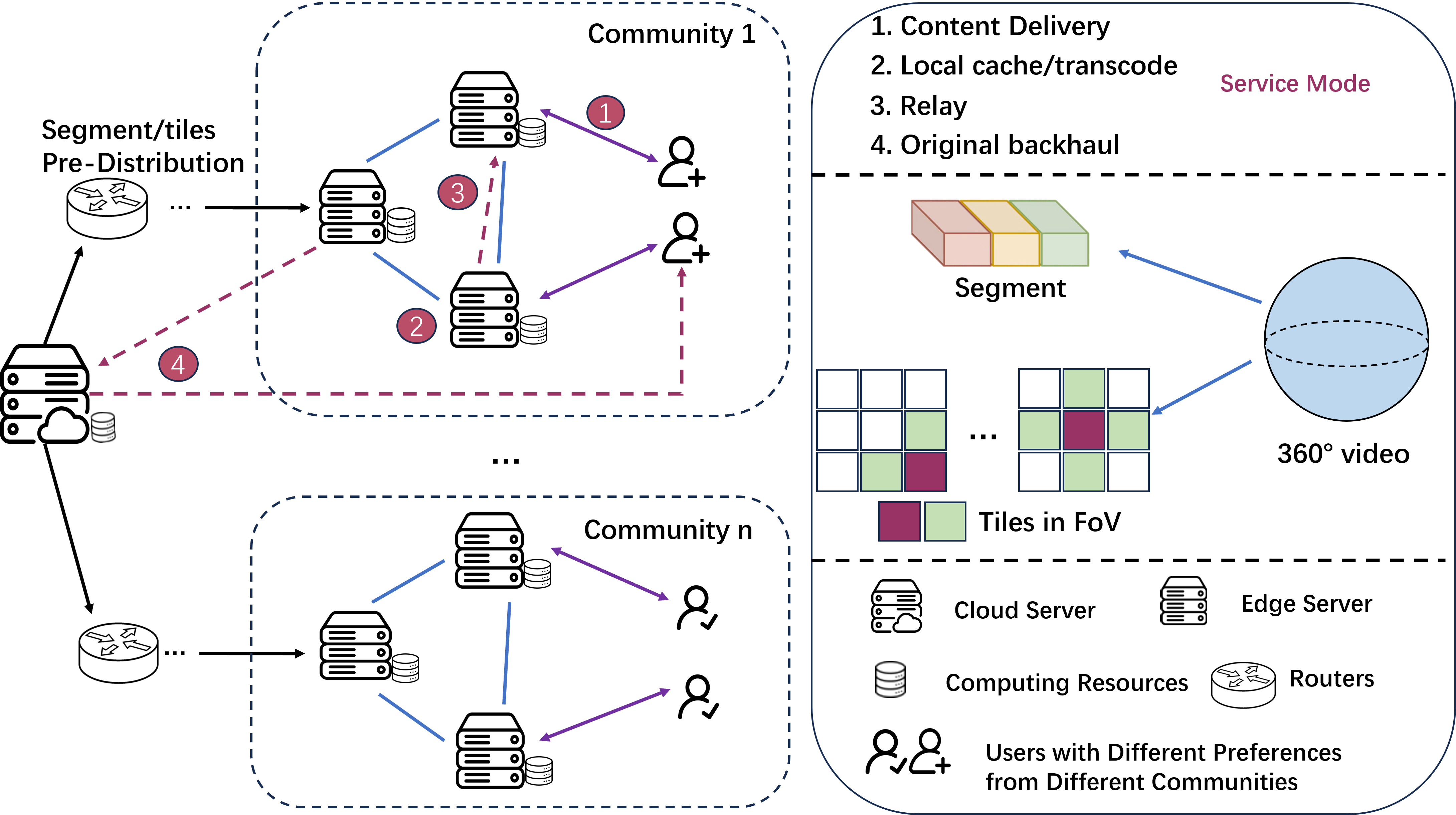}
    \caption{Hierarchical ImCDN architecture for cooperative
    $360^\circ$ video delivery across heterogeneous edge communities.}
    \label{fig:cdn_network_system}
\end{figure}

We consider a hierarchical ImCDN, as illustrated in Fig.~\ref{fig:cdn_network_system}, composed of a cloud origin server $o$, a set of edge servers $\mathcal{E}$, a set of users $\mathcal{U}$, and relay nodes. The cloud stores the complete content catalog, whereas the edge servers provide caching and computing resources close to the users. Relay nodes forward data over multi-hop paths connecting the cloud, edge servers, and users, without caching content or performing video processing. \textcolor{black}{Therefore, the cloud origin and edge servers act as content sources.} 


The edge servers are partitioned into $N_{\mathrm{co}}$ heterogeneous communities, each comprising a subset of edge servers and their associated users. Edge servers within a community experience related content demands, while communities may differ in caching and computing capacities, user populations, and content-popularity distributions. Each community has a controller responsible for routing and bandwidth allocation over its local links. User requests are typically assigned to a serving edge within their community. Content delivery is cooperative: a requested item may be served from an edge cache, generated through edge transcoding, retrieved from a neighboring edge server, or fetched from the cloud origin. Traffic from different communities may nevertheless traverse the same multi-hop backbone and relay infrastructure, creating contention for shared network capacity.

Each $360^\circ$ video $v\in\mathcal{V}$ is divided into $N_v$ segments of duration $\Delta t$, where $s \in \mathcal{S}_v=\{1,\ldots,N_v\}$ denotes the segment index. Each segment is represented on an $n_{\mathrm{cols}}\times n_{\mathrm{rows}}$ equirectangular tile grid. 
We consider a low-rate panoramic base segment and two classes of viewport-dependent enhancement tiles. 
A base segment $m=(v,s)$, where $v\in\mathcal{V}$ and
$s\in\mathcal{S}_v$, covers the complete panorama, is viewport-independent and
required for uninterrupted playback. Enhancement tiles
are indexed by $j=(v,s,\kappa,\ell)$, where $\kappa$
denotes the spatial tile and
$\ell\in\mathcal{L}=\{\textsf{Top},\textsf{Near}\}$
denotes its quality class. A \textsf{Top} tile provides
the target viewport quality, while a \textsf{Near} tile
provides lower-quality coverage of neighboring or
uncertain viewport regions.
Let $\mathcal{M}$ and $\mathcal{J}$ denote the sets of
base segments and enhancement tiles, respectively.
The complete content-item set is
$\mathcal{C}=\mathcal{M}\cup\mathcal{J}$, where $b_c$
denotes the size of item $c\in\mathcal{C}$.
For each segment $m$, let
$\mathcal{C}_{v,s}\subseteq\mathcal{C}$ denote its
associated content items.



At each epoch $\tau$, user $u$ requests exactly one segment of video $v$,
consisting of its base layer and the enhancement tiles corresponding to
the user's FoV.  The requested item set for this individual user is
$\mathcal{R}_{u,\tau}
=\{m_{u,\tau}\}\cup\mathcal{J}^{\mathrm{FoV}}_{u,\tau}$,
where $m_{u,\tau}$ denotes the single requested base segment, so
$\{m_{u,\tau}\}$ is a singleton set, and
$\mathcal{J}^{\mathrm{FoV}}_{u,\tau}$ contains the requested enhancement
tiles for the same segment. 




Content transmissions are modeled as flows. Each flow
$f$ carries a set of content items
$\mathcal{C}_f\subseteq\mathcal{C}$, with total payload
size $b_f=\sum_{c\in\mathcal{C}_f}b_c$.
Thus, content placement, caching, computation, association, and QoE are modeled at the item level, whereas routing and bandwidth allocation are modeled at the flow level.

\subsection{Communication and Link Model}
\label{subsec:comm_underlay}

The underlying communication network is modeled as a directed graph
containing the cloud origin, edge servers, relay nodes,
users, while the directed edges represent physical
links.
The link set is partitioned into
backbone links $\mathcal{A}^{e}_{\mathrm{bb}}$ and access links
$\mathcal{A}^{e}_{\mathrm{ac}}$, where the latter connect users to
the relay network. Each link $r$ has propagation latency $\delta_r$,
nominal capacity $C_r^{\mathrm{nom}}$, and per-bit energy coefficient
$\varepsilon_r$, while $d_{r}$ denotes the geographic distance between
its endpoints. 


Following a distance-based propagation model~\cite{kurose2021topdown}, the
per-link latency is
\begin{equation}
\delta_r=
\begin{cases}
\delta_0^{\mathrm{bb}}+\kappa_{\mathrm{prop}}d_{r},
& r\in\mathcal{A}^{e}_{\mathrm{bb}},\\[2pt]
\max\!\left\{\delta_{\min}^{\mathrm{ac}},
\delta_0^{\mathrm{ac}}+\kappa_{\mathrm{prop}}d_{r}+\xi_r\right\},
& r\in\mathcal{A}^{e}_{\mathrm{ac}},
\end{cases}
\label{eq:link_latency}
\end{equation}
where $\delta_0^{\mathrm{bb}}$ and $\delta_0^{\mathrm{ac}}$ are the
baseline backbone and access delays, $\kappa_{\mathrm{prop}}$ is the
propagation delay per unit distance, $\xi_r\sim
\mathcal{N}(0,\sigma_{\mathrm{ac}}^2)$ models access-layer delay
variability, and $\delta_{\min}^{\mathrm{ac}}$ enforces a minimum access
latency.


At epoch $\tau$, link $r$ has an available capacity budget
$C_r(\tau)\triangleq\mathrm{cap}_r(\tau)\leq C_r^{\mathrm{nom}}$.
This budget is shared by all active cloud-to-edge push, fallback-fetch,
and edge-to-user delivery flows traversing the link. 
The feasible
end-to-end rate of a multi-hop flow is limited by the bottleneck link on its
selected path. 

\subsection{Cloud Server Model: Predictive Push and Association}
\label{subsec:cloud_server_model}

The cloud stores the complete content catalog
$\mathcal{C}$ and coordinates predictive content
pre-distribution and request association.
Specifically, it selects which content items are
proactively pushed to edge servers and, for
each incoming user request, determines the serving
edge and the fallback source for any requested item
unavailable at that edge.

\textcolor{black}{For users in $\mathcal{U}_{i,v}(\tau)$ requesting video $v$ at edge $i$,
we collect viewport samples and count how often each spatial tile is
viewed within a segment. We omit $\tau$ from the subscripts below for
brevity. The spatial partition is fixed across segments, so tile index
$\kappa\in\mathcal{K}$ refers to the same viewing region throughout
video $v$.
Viewports are sampled at a fixed rate. Let $\mathcal{T}_s$ denote the
sampling instants within segment $s$, and let
$\mathcal{V}_u(t)\subseteq\mathcal{K}$ contain the tiles covered by
user $u$'s viewport at instant $t$. The aggregate viewport count is
\begin{equation}
    c_{i,v,s,\kappa}
    =
    \sum_{u\in\mathcal{U}_{i,v}(\tau)}
    \sum_{t\in\mathcal{T}_s}
    \mathbb{I}\{\kappa\in\mathcal{V}_u(t)\}.
    \label{eq:cloud_tile_dwell}
\end{equation}
Thus, each sample contributes one count for every tile covered
by the user's viewport. At a fixed sampling rate,
$c_{i,v,s,\kappa}$ is proportional to the aggregate
time that tile $\kappa$ remains within users' FoVs,
reflecting both the number of viewers and their
viewing durations.}


\textcolor{black}{Since viewport feedback arrives with a one-segment delay, the cloud
uses $c_{i,v,s-1,\kappa}$ to estimate demand for tile $\kappa$ in
target segment $s$. To capture recent changes in viewing behavior,
it compares the viewport counts for the same spatial tile in the
two most recently observed segments:
\begin{equation}
    \sigma_{i,v,s,\kappa}
    =
    \left|
    c_{i,v,s-1,\kappa}-c_{i,v,s-2,\kappa}
    \right|.
    \label{eq:cloud_tile_uncertainty}
\end{equation}
A larger $\sigma_{i,v,s,\kappa}$ indicates a greater change in
aggregate viewing demand, while a value near zero indicates similar
counts across the two segments. This difference provides a
demand-change indicator for proactive pushing.}


For each edge $i$, video $v$, and segment $s$, we
define the Top and Near tile sets based on the
predicted FoV demand of users in $\mathcal{U}_{i,v}(\tau)$.
The Top set $\mathcal{J}^{\mathrm{Top}}_{i,v,s}(\tau)$
contains the $M_{\mathrm{top}}$ tiles with the highest
aggregate predicted demand among users associated
with edge $i$.
Tiles exhibiting sufficiently large demand shifts
among these users form the high-uncertainty set
$\mathcal{J}^{\mathrm{unc}}_{i,v,s}(\tau)
=\{\kappa\in\mathcal{K}\mid
\sigma_{i,v,s,\kappa}(\tau)\ge\tau_{\sigma}\}$.
The Near set for edge $i$ combines the spatial neighbors of the Top tiles with these
high-uncertainty tiles, excluding the Top tiles themselves:
$\mathcal{J}^{\mathrm{Near}}_{i,v,s}(\tau)
=
\big(
\mathcal{N}_{8}(\mathcal{J}^{\mathrm{Top}}_{i,v,s}(\tau))
\cup
\mathcal{J}^{\mathrm{unc}}_{i,v,s}(\tau)
\big)
\setminus
\mathcal{J}^{\mathrm{Top}}_{i,v,s}(\tau)$,
where $\mathcal{N}_8(\cdot)$ denotes the $8$-connected (Moore)
neighborhood on the equirectangular grid. 
Thus, the Top set identifies tiles with the highest
predicted viewport demand at edge $i$, whereas
the Near set provides additional coverage against
changes in the viewport demand of its associated users.

\textcolor{black}{
For each edge $i$, the cloud considers the next $L$ segments of
each video requested by users in $\mathcal{U}_{i,v}(\tau)$.
Let $y_{i,c}(\tau)=1$ if content item $c$ is cached at edge $i$,
and $0$ otherwise. Within this lookahead window,
$\mathcal{M}^{L}_i(\tau)$ contains the uncached base segments
$m=(v,s)$, while $\mathcal{J}^{\mathrm{cand}}_i(\tau)$ contains
the uncached enhancement tiles selected by the Top and Near
sets at their respective quality classes. The complete push
candidate set is
$    \mathcal{C}^{\mathrm{cand}}_i(\tau)
    =
    \mathcal{M}^{L}_i(\tau)
    \cup
    \mathcal{J}^{\mathrm{cand}}_i(\tau)$.
Uncached enhancement tiles may also be generated locally,
subject to source-content availability and computing constraints.
}

When a request $\mathcal{R}_{u,\tau}$ arrives from
user $u$ at epoch $\tau$, the cloud evaluates
candidate serving edges based on their current
caching and computing states.
The request comprises the base segment
$m_{u,\tau}=(v,s)$ and the enhancement tiles
corresponding to the user's FoV, i.e.,
$\mathcal{R}_{u,\tau}
=\{m_{u,\tau}\}\cup\mathcal{J}^{\mathrm{FoV}}_{u,\tau}$,
as described in Section II.
For each candidate edge $i$, the request-coverage
ratio measures the fraction of the requested
content, weighted by item size, that edge $i$
can provide from its cache or through local
tile generation,
\begin{equation}
    \Gamma^{\mathrm{req}}_{i,u,\tau}
    =
    \frac{
    \sum_{c\in\mathcal{R}_{u,\tau}}
    b_c\, A_{i,c}(\tau)
    }{
    \sum_{c\in\mathcal{R}_{u,\tau}}
    b_c
    }
    \in[0,1],
    \label{eq:request_coverage_ratio}
\end{equation}
where $A_{i,c}(\tau)=1$ indicates that item $c$ is available at edge $i$,
either directly or through feasible local generation, and
$A_{i,c}(\tau)=0$ otherwise.

\subsection{Edge Server Model: Dual-Cache Architecture and On-Demand Computation}
\label{subsec:edge_server_model}

Each edge server $i$ maintains two logically separate caches:
a segment cache with capacity $B^{\mathrm{seg}}_i$ and a tile cache with
capacity $B^{\mathrm{tile}}_i$, and has a limited compute budget
$C^{\mathrm{comp}}_i$.  Using the caching state
$y_{i,c}(\tau)\in\{0,1\}$ defined above, the cache-capacity constraints for all $i\in\mathcal{E}$ are
\begin{align}
    \sum_{m\in\mathcal{M}} y_{i,m}(\tau)\, b_m
    &\le
    B^{\mathrm{seg}}_i, \
    \sum_{j\in\mathcal{J}} y_{i,j}(\tau)\, b_j
    \le
    B^{\mathrm{tile}}_i.
    \label{eq:cache_capacity}
\end{align}

At each epoch, $x_{i,j}(\tau)\in\{0,1\}$ indicates that edge $i$ generates
tile item $j$ when $x_{i,j}(\tau)=1$, or 0, otherwise.  $b^{\mathrm{comp}}_j$ denotes its corresponding compute
workload. The compute-capacity constraint is
\begin{equation}
    \sum_{j\in\mathcal{J}} b^{\mathrm{comp}}_j\, x_{i,j}(\tau)
    \le
    C^{\mathrm{comp}}_i,
    \qquad
    \forall i\in\mathcal{E}.
    \label{eq:edge_compute_capacity}
\end{equation}

Edge-side tile generation is constrained by the
available content representations. A
$\textsf{Top}$-quality tile cannot be reconstructed
from the low-rate base segment; therefore,
$x_{i,(v,s,k,\textsf{Top})}(\tau)=0$.
A $\textsf{Near}$-quality tile can be generated
by transcoding its corresponding cached
$\textsf{Top}$-quality tile, which requires
$x_{i,(v,s,k,\textsf{Near})}(\tau)
\leq y_{i,(v,s,k,\textsf{Top})}(\tau)$.
To avoid redundant computation, we further impose
$x_{i,(v,s,k,\textsf{Near})}(\tau)
\leq 1-y_{i,(v,s,k,\textsf{Near})}(\tau)$.
These conditions hold for all $i\in\mathcal{E}$,
$v\in\mathcal{V}$, $s\in\mathcal{S}_v$, and
$k\in\mathcal{I}$.

For each content item $c\in\mathcal{C}$, the
cache-availability indicator at edge $i$ is
$\psi^{\mathrm{cache}}_{i,c}(\tau)=y_{i,c}(\tau)$.
The local-generation indicator is
$\psi^{\mathrm{comp}}_{i,c}(\tau)=x_{i,c}(\tau)$
for $c\in\mathcal{J}$ and zero for
$c\in\mathcal{M}$, since base segments cannot
be generated locally.
Accordingly, the local content-availability
indicator is
$A_{i,c}(\tau)=
\mathbb{I}\{\psi^{\mathrm{cache}}_{i,c}(\tau)
+\psi^{\mathrm{comp}}_{i,c}(\tau)\}$.
Thus, a content item is available for service
at edge $i$ if it is cached or selected for
feasible local generation, with the associated
computation delay accounted for in
Section~II-E.
Since the cloud stores the complete content
catalog, $A_{o,c}(\tau)=1$ for all
$c\in\mathcal{C}$.



At the end of epoch $\tau$, each edge $i$ updates
its caches by admitting newly available content
and evicting resident items, subject to the
cache-capacity constraints in
\eqref{eq:cache_capacity}.
Let $\mathrm{arr}_{i,c}(\tau)\in\{0,1\}$
indicate whether content item $c$ becomes
available for cache admission at edge $i$
during epoch $\tau$.
The binary variables
$\theta_{i,c}(\tau),\mathrm{ev}_{i,c}(\tau)
\in\{0,1\}$ indicate whether item $c$ is
admitted into or evicted from the cache of
edge $i$ at the end of epoch $\tau$,
respectively.
The cache state evolves as 
\begin{equation}
y_{i,c}(\tau+1)
=
\max\big\{
y_{i,c}(\tau),
\theta_{i,c}(\tau)\mathrm{arr}_{i,c}(\tau)
\big\}
-
\mathrm{ev}_{i,c}(\tau).
\label{eq:edge_cache_transition}
\end{equation}

Admission applies only to newly available,
uncached items, requiring
$\theta_{i,c}(\tau)\leq
\mathrm{arr}_{i,c}(\tau)(1-y_{i,c}(\tau))$,
while eviction applies only to resident items,
requiring
$\mathrm{ev}_{i,c}(\tau)\leq y_{i,c}(\tau)$,
for all $i\in\mathcal{E}$ and
$c\in\mathcal{C}$.
The updated cache state must also satisfy
\eqref{eq:cache_capacity}.

To prioritize cached items for eviction,
we define a default eviction score based on
the time since their last access, their
residence time in the cache, and their
access frequency.
Let $\tau^{\mathrm{acc}}_{i,c}$ and
$\tau^{\mathrm{ins}}_{i,c}$ denote the last-access
and insertion epochs of item $c$, respectively,
and let $n^{\mathrm{acc}}_{i,c}$ denote its
access count. The eviction score is
\begin{equation}
    \mathrm{sc}_{i,c}(\tau)
    =
    w_{\mathrm{rec}}\big(\tau-\tau^{\mathrm{acc}}_{i,c}\big)
    +
    w_{\mathrm{age}}\big(\tau-\tau^{\mathrm{ins}}_{i,c}\big)
    +
    \frac{w_{\mathrm{frq}}}
    {\max\{1,n^{\mathrm{acc}}_{i,c}\}},
\label{eq:edge_eviction_score}
\end{equation}
where $w_{\mathrm{rec}},w_{\mathrm{age}},
w_{\mathrm{frq}}\geq 0$ are weighting
parameters.
Higher scores indicate items that have been accessed less recently or frequently, or have remained in the cache longer. Accordingly, the default rule prioritizes resident items for eviction in decreasing order of $\mathrm{sc}_{i,c}(\tau)$.
Section~IV-A introduces a learned cache-management policy that replaces this fixed ranking with adaptive admission and eviction priorities.

For each requested item $c\in\mathcal{R}_{u,\tau}$,
let $s^\star(u,c,\tau)\in\mathcal{N}$ denote
the selected content source, as determined by
request association and fallback selection.
The item may be supplied by the serving edge
from its cache or through on-demand tile generation,
retrieved from a neighboring edge through the
relay network, or fetched from the cloud origin.

The edge-assisted hit rate measures the fraction
of requested items supplied without accessing
the cloud origin:
\begin{equation}
\mathrm{HR}^{\mathrm{edge}}(\tau)
=
\frac{
\sum_{u\in\mathcal{U}}
\sum_{c\in\mathcal{R}_{u,\tau}}
\mathbb{I}\{s^\star(u,c,\tau)\in\mathcal{E}\}
}{
\sum_{u\in\mathcal{U}}
|\mathcal{R}_{u,\tau}|+\epsilon
}.
\label{eq:edge_assisted_hit_rate}
\end{equation}
where $\epsilon>0$ prevents division by zero
when no requests are active.
Unlike a conventional cache hit rate,
this metric also accounts for items generated
locally or retrieved from neighboring edge servers.

\subsection{Delay, Energy, and QoE Metrics}
\label{subsec:delay_energy_completion}

Content transfers are modeled as flows over the shared multi-hop network.
For each flow $f$ at epoch $\tau$, let $b_f$
denote its payload size and $W_f(\tau)$
its allocated end-to-end transmission rate. Let $\mathcal{A}^{e}$ denote the set
of communication links, and
$\chi_{r,f}(\tau)\in\{0,1\}$ indicate whether
flow $f$ traverses link $r\in\mathcal{A}^{e}$.
For each link $r$, $\delta_r(\tau)$ denotes its
propagation delay, $q_r(\tau)$ its queued
data volume, and $C_r(\tau)$ its
available capacity.
The propagation, transmission, and queueing
delays of flow $f$ are
$T_f^{\mathrm{prop}}(\tau)
=\sum_{r\in\mathcal{A}^{e}}
\chi_{r,f}(\tau)\delta_r$,
$T_f^{\mathrm{tx}}(\tau)=b_f/W_f(\tau)$,
and
$T_f^{\mathrm{queue}}(\tau)
=\sum_{r\in\mathcal{A}^{e}}
\chi_{r,f}(\tau)q_r(\tau)/C_r(\tau)$,
respectively.

Flows requiring on-demand tile generation at
their source edge incur additional computation
delay. At edge $i$, generation tasks are processed
in admission order. Let
$\mathcal{Q}^{\mathrm{comp}}_{i,f}(\tau)$
contain the scheduled tasks up to and including
the last task required by flow $f$. The
corresponding computation delay is
$T_f^{\mathrm{edge}}(\tau)
=\frac{\Delta t}
{C_i^{\mathrm{comp}}}
\sum_{j\in\mathcal{Q}^{\mathrm{comp}}_{i,f}(\tau)}
b_j^{\mathrm{comp}}$,
and is zero if no tile generation is required. Recall that $\Delta t$ is the video
segment duration, $C_i^{\mathrm{comp}}$
denotes the computing workload that edge $i$
can process per segment interval, and
$b_j^{\mathrm{comp}}$ is the computing workload
required to generate tile $j$.
A tile requested by multiple users is generated
only once at each edge.

The completion time of flow $f$ is 
\begin{equation}
\begin{aligned}
T_f^{\mathrm{fct}}(\tau)
=
T_f^{\mathrm{prop}}(\tau)
+
T_f^{\mathrm{queue}}(\tau)
+
T_f^{\mathrm{tx}}(\tau)
+
T_f^{\mathrm{edge}}(\tau),
\end{aligned}
\label{eq:unified_completion_time}
\end{equation}
The edge-computation energy is
$E_i^{\mathrm{comp}}(\tau)
=\sum_{j\in\mathcal{J}}
\varepsilon^{\mathrm{comp}}_{i,j}
b_j^{\mathrm{comp}}x_{i,j}(\tau)$,
where $\varepsilon^{\mathrm{comp}}_{i,j}$
is the energy cost per unit computing workload.
The transmission energy of flow $f$ is
$E_f^{\mathrm{tx}}(\tau)
=b_f\sum_{r\in\mathcal{A}^{e}}
\varepsilon_r\chi_{r,f}(\tau)$.

A user request $\mathcal{R}_{u,\tau}$ is complete
when all flows carrying its requested items have
finished. Let $\mathcal{F}^{\mathrm{del}}_\tau$
and $\mathcal{F}^{\mathrm{fetch}}_\tau$
denote the sets of edge-to-user delivery
and cloud-to-user fallback-fetch flows active
at epoch $\tau$, respectively. For user $u$, these flows are
$\mathcal{F}_{u,\tau}
=\{f\in\mathcal{F}^{\mathrm{del}}_{\tau}
\cup\mathcal{F}^{\mathrm{fetch}}_{\tau}
\mid d_f=u\}$,
where $d_f$ denotes the destination of flow $f$.
The request completion time is
$T_u^{\mathrm{req}}(\tau)
=\max_{f\in\mathcal{F}_{u,\tau}}
T_f^{\mathrm{fct}}(\tau)$.

We evaluate QoE through delivery timeliness
and edge-delivered viewport quality, two
important aspects of adaptive
streaming~\cite{yin2015control,qian2018flare,
xie2017360probdash}.
For each requested item
$c\in\mathcal{R}_{u,\tau}$, let
$f_{u,c}(\tau)$ denote its associated flow,
with completion time
$T^{\mathrm{item}}_{u,c}(\tau)
=T^{\mathrm{fct}}_{f_(\tau)}(\tau)$.
Using $\Delta t$ as the
delivery deadline, the overtime and
on-time indicator are
$O_{u,c}(\tau)
=[T^{\mathrm{item}}_{u,c}(\tau)
-\Delta t]^+$
and
$\eta_{u,c}(\tau)
=\mathbb{I}\{O_{u,c}(\tau)=0\}$,
respectively, where $[x]^+=\max\{x,0\}$.

Let $\mathcal{R}(\tau)
=\{(u,c):u\in\mathcal{U},
c\in\mathcal{R}_{u,\tau}\}$ denote all
item requests in epoch $\tau$.
Averaging $O_{u,c}(\tau)$,
$\eta_{u,c}(\tau)$, and
$T^{\mathrm{item}}_{u,c}(\tau)$
over $\mathcal{R}(\tau)$ yields the mean
overtime $\overline{O}(\tau)$,
on-time ratio $\eta(\tau)$, and
mean item completion time $\overline{T}^{ict}(\tau)$,
respectively. Missing the base-segment
deadline may cause playback interruption.

To measure edge-delivered viewport quality,
let $\ell^\star_{u,k}(\tau)$ and
$\widehat{\ell}_{u,k}(\tau)$ denote the
requested and edge-delivered quality
classes of viewport tile $k$, respectively.
Here,
$\widehat{\ell}_{u,k}(\tau)
\in\{\textsf{Top},\textsf{Near},\varnothing\}$,
where $\varnothing$ indicates that the tile
is not supplied by an edge, including
cloud-origin fallback.

Let $n^{ab}(\tau)$ count requested viewport
tiles with requested class $a$ and
edge-delivered class $b$, where
$a,b\in\{\mathrm{T},\mathrm{N}\}$
represent \textsf{Top} and \textsf{Near}.
The Edge-Delivered Quality Score (DQS) is
\begin{equation}
\mathrm{DQS}(\tau)=
\frac{n^{\mathrm{TT}}+n^{\mathrm{NN}}
+n^{\mathrm{NT}}+\rho_{\mathrm q}n^{\mathrm{TN}}}
{N^{\mathrm{req}}(\tau)},
\label{eq:qoe_dqs}
\end{equation}
where $N^{\mathrm{req}}(\tau)$ is the number
of requested viewport tiles, and
$\rho_{\mathrm q}\in[0,1]$ assigns
partial credit to a \textsf{Top} request
served at \textsf{Near} quality.
The epoch argument is omitted from the
counts for brevity. Tiles supplied by an
edge at or above their requested quality
receive full credit, whereas origin-only
deliveries receive no DQS credit.

The aggregate QoE penalty accounts for
delivery delays through the capped mean
overtime $\overline{O}(\tau)$ and the
fraction of items missing their deadlines,
$1-\eta(\tau)$. It also penalizes excess
mean item completion time above a reference
$T^{\mathrm{ref}}>0$ and insufficient
edge-delivered viewport quality through
$1-\mathrm{DQS}(\tau)$.
Let $O_{\max}>0$ denote the overtime cap,
and let $\alpha_{\mathrm{ot}}$,
$\alpha_{\mathrm{late}}$,
$\alpha_{\mathrm{wait}}$, and
$\alpha_{\mathrm{qual}}$ be nonnegative
weighting factors. The resulting QoE penalty is
\begin{equation}
\begin{aligned}
&\mathcal{L}^{\mathrm{QoE}}(\tau)
={}\alpha_{\mathrm{ot}}
\min\{\overline{O}(\tau),O_{\max}\}
+\alpha_{\mathrm{late}}(1-\eta(\tau))\\
&+\alpha_{\mathrm{wait}}
\frac{[\overline{T}^{ict}(\tau)-T^{\mathrm{ref}}]^+}{T^{\mathrm{ref}}}
+\alpha_{\mathrm{qual}}(1-\mathrm{DQS}(\tau)).
\end{aligned}
\label{eq:qoe_epoch_total}
\end{equation}

\section{\textcolor{black}{Problem Formulation}}
\label{sec:problem}

We present ImCDN, a cooperative content delivery
framework for tiled $360^\circ$ video streaming
across heterogeneous edge communities interconnected
by a shared multi-hop network. ImCDN coordinates
content delivery through four interdependent
optimization problems: proactive content pushing
($\mathbf{P1}$), edge caching and computation
($\mathbf{P2}$), request association and fallback
source selection ($\mathbf{P3}$), and multi-hop
routing and bandwidth allocation ($\mathbf{P4}$).
The first three problems determine where content
is pushed, cached, generated, and served, while
$\mathbf{P4}$ allocates network resources to the
resulting flows. These problems are coupled through
content availability, resource utilization,
network congestion, and cache-state evolution.

\subsection{P1: Proactive Content Pushing}
\label{subsec:p1_cloud_push}

$\mathbf{P1}$ selects candidate content items for proactive
pushing from the cloud to each edge. Let
$p^{\mathrm{push}}_{i,c}(\tau)\in\{0,1\}$ indicate whether
$c\in\mathcal{C}^{\mathrm{cand}}_i(\tau)$ is selected.
For a base segment $m=(v,s)$ and an enhancement tile
$j=(v,s,\kappa,\ell)$, the push utilities are
\begin{align}
\Theta^{\mathrm{push}}_{i,m}(\tau)
&=
\eta_{\mathrm{base}}\,
|\mathcal{U}_{i,v}(\tau)|
-
\beta_n\,
\widetilde{C}^{\mathrm{push}}_{o,i,m}(\tau),
\label{eq:pf_tile_push_value}
\\
\Theta^{\mathrm{push}}_{i,j}(\tau)
&=
v_{\ell}\,c_{i,v,s-1,\kappa}
+
v^{\mathrm{risk}}_{\ell}\,\sigma_{i,v,s,\kappa}
-
\beta_n\,
\widetilde{C}^{\mathrm{push}}_{o,i,j}(\tau).
\notag
\end{align}
Here, $|\mathcal{U}_{i,v}(\tau)|$ is the number of users
at edge $i$ requesting video $v$, used to estimate
base-segment demand. For enhancement tiles,
$c_{i,v,s-1,\kappa}$ is the aggregate viewport sampling
count from the preceding segment, used to predict demand
for spatial tile $\kappa$ in segment $s$.
The demand-shift indicator $\sigma_{i,v,s,\kappa}$,
defined in~\eqref{eq:cloud_tile_uncertainty}, measures
the change in this count between the two most recently
observed segments.
The quantity $\widetilde{C}^{\mathrm{push}}_{o,i}(\tau)$ is the estimated
latency of the cloud-to-edge path of edge $i$, normalized by its maximum over
all edges. Since it is common to all candidates of edge $i$, it acts as a
per-edge threshold that discourages pushing low-demand items to distant edges.
The nonnegative weights $\eta_{\mathrm{base}}$,
$v_{\ell}$, $v^{\mathrm{risk}}_{\ell}$, and $\beta_n$
control the contributions of base demand, tile demand,
demand variation, and transfer cost, respectively.

The proactive pushing problem maximizes the total
utility of the selected items:
\begin{subequations}
\label{eq:pf_p1_problem}
\begin{align}
\mathbf{P1:}
&\max_{\{p^{\mathrm{push}}_{i,c}(\tau)\}}
U^{\mathrm{push}}(\tau)
\triangleq
\sum_{i\in\mathcal{E}}
\sum_{c\in\mathcal{C}^{\mathrm{cand}}_i(\tau)}
\Theta^{\mathrm{push}}_{i,c}(\tau)\,
p^{\mathrm{push}}_{i,c}(\tau)
\label{eq:pf_p1_objective}
\\
\mathrm{s.t.}\quad&
\sum_{c\in\mathcal{C}^{\mathrm{cand}}_i(\tau)}
b_c\,p^{\mathrm{push}}_{i,c}(\tau)
\le B^{\mathrm{push}}_i(\tau),
\quad \forall i\in\mathcal{E},
\label{eq:pf_p1_budget}
\\
&
p^{\mathrm{push}}_{i,c}(\tau)\in\{0,1\},
\quad
\forall i\in\mathcal{E},\
c\in\mathcal{C}^{\mathrm{cand}}_i(\tau).
\label{eq:pf_p1_binary}
\end{align}
\end{subequations}
where $b_c$ denotes the size of item $c$, and
$B_i^{\mathrm{push}}(\tau)$ is the per-epoch push-volume
budget for edge $i$, determined from the available
cloud-to-edge link capacities after accounting for
shared traffic and path bottlenecks.

The cloud solves $\mathbf{P1}$ once per epoch using feedback
from the preceding epoch. For fixed predicted utilities and
per-edge push budgets, $\mathbf{P1}$ is a separable binary
integer linear optimization problem that decomposes into
$|\mathcal{E}|$ independent 0--1 knapsack problems.
The size rescaling, dynamic-programming solution, and
complexity analysis are detailed in Section~S-I of the
Supplementary Material. The selected items generate push
flows managed by $\mathbf{P4}$, while successfully
transferred items become eligible for cache admission
under $\mathbf{P2}$.

\subsection{P2: Edge Caching and On-Demand Computation}
\label{subsec:p2_edge}

Following the proactive pushing decisions of
$\mathbf{P1}$, $\mathbf{P2}$ jointly optimizes
cache management and on-demand tile generation
at edge servers. During epoch $\tau$, each edge
determines which requested tiles to generate
locally and which newly available content items,
including successfully delivered push items,
to admit into its cache. It also selects
resident items for eviction, thereby updating
the cache state for epoch $\tau+1$.
These decisions aim to improve content
availability and QoE while accounting for
computing costs and cache replacement.

We define the edge utility
$U_i^{\mathrm{edge}}(\tau)$ to capture the
benefits of local and cooperative content
delivery relative to QoE degradation and
resource consumption:
\begin{equation}
\begin{aligned}
U^{\mathrm{edge}}_i(\tau)
={}&
\beta_{\mathrm{dir}}h^{\mathrm{dir}}_i(\tau)
+\beta_{\mathrm{rel}}h^{\mathrm{rel}}_i(\tau)
-\beta_{\mathrm{QoE}}\mathcal{L}^{\mathrm{QoE}}_i(\tau)
\\
&-\beta_{\mathrm{orig}}B^{\mathrm{orig\mbox{-}req}}_i(\tau)
-\beta_{\mathrm{comp}}E^{\mathrm{comp}}_i(\tau)
\\
&-\beta_{\mathrm{wait}}\overline{T}_{i}^{ict}(\tau)
-\beta_{\mathrm{churn}}
\sum_{c\in\mathcal{C}}b_c\,\mathrm{ev}_{i,c}(\tau).
\end{aligned}
\label{eq:pf_edge_utility}
\end{equation}
where $h^{\mathrm{dir}}_i(\tau)$ denotes the
local-service hit ratio, with a discount factor
$\gamma_{\mathrm{c}}\in[0,1]$ applied to
on-demand computation hits, and
$h^{\mathrm{rel}}_i(\tau)$ is the fraction of
requested items supplied by neighboring edge
servers. The quantities
$\mathcal{L}^{\mathrm{QoE}}_i(\tau)$,
$B^{\mathrm{orig\mbox{-}req}}_i(\tau)$, and
$E^{\mathrm{comp}}_i(\tau)$ denote the QoE
penalty, cloud-origin traffic, and local
computation energy, respectively, while
$\overline{T}_{i}^{ict}(\tau)$ is the mean item completion time
for requests assigned to edge $i$. The term
$\sum_{c\in\mathcal{C}}b_c\,
\mathrm{ev}_{i,c}(\tau)$ measures the total
volume of evicted content, where
$\mathrm{ev}_{i,c}(\tau)$ is the eviction
indicator. All $\beta_{\bullet}\geq0$ are
nonnegative weighting factors.


\textcolor{black}{
Let $\mathbf{x}$, $\boldsymbol{\theta}$, and
$\mathbf{ev}$ collect the tile-generation,
cache-admission, and eviction decisions,
respectively, across all edges and epochs
in the control horizon $\mathcal{T}$.
The cache state $\mathbf{y}(\tau)$ is updated
through admission and eviction according
to~\eqref{eq:edge_cache_transition}, with
admission restricted to content available
from local generation or successful transfer.
The objective of $\mathbf{P2}$ is to maximize
the expected aggregate edge utility.
All constraints below apply to each edge
$i\in\mathcal{E}$ and epoch $\tau\in\mathcal{T}$,
with $c\in\mathcal{C}$ indexing content items
and $j\in\mathcal{J}$ indexing enhancement tiles.
}
\begin{subequations}
\label{eq:pf_p2a_problem}
\begin{align}
\mathbf{P2:}\quad
&\max_{\mathbf{x},\boldsymbol{\theta},\mathbf{ev}}
\sum_{\tau\in\mathcal{T}}
\mathbb{E}\left[
\sum_{i\in\mathcal{E}}
U^{\mathrm{edge}}_i(\tau)
\right]
\label{eq:pf_p2_objective}
\\
\mathrm{s.t.}\quad
&
\eqref{eq:cache_capacity},\
\eqref{eq:edge_compute_capacity},
\label{eq:pf_p2_resource_constraints}
\\
&
\eqref{eq:edge_cache_transition},
\label{eq:pf_p2_transition}
\\
&
\theta_{i,c}(\tau)
\leq
\mathrm{arr}_{i,c}(\tau)
\bigl(1-y_{i,c}(\tau)\bigr),
\label{eq:pf_p2_admission}
\\
&
\mathrm{ev}_{i,c}(\tau)\leq y_{i,c}(\tau),
\label{eq:pf_p2_eviction}
\\
&
x_{i,j}(\tau),\
\theta_{i,c}(\tau),\
\mathrm{ev}_{i,c}(\tau)\in\{0,1\}.
\label{eq:pf_p2_binary}
\end{align}
\end{subequations}

Constraints~\eqref{eq:pf_p2_resource_constraints}
enforce cache-storage and computing-capacity limits,
while~\eqref{eq:pf_p2_transition} updates the cache
state through admission and eviction.
Constraint~\eqref{eq:pf_p2_admission} restricts admission
to available, uncached items, and
\eqref{eq:pf_p2_eviction} restricts eviction to cached
items. Constraint~\eqref{eq:pf_p2_binary} enforces
binary decisions. The updated cache state must satisfy
the storage limit, and tile generation must satisfy
the representation-feasibility conditions in
Section~\ref{subsec:edge_server_model}.


$\mathbf{P2}$ is coupled across epochs because
cache admission and eviction affect future content
availability. Its outcomes also depend on the push
selections of $\mathbf{P1}$, the request association
and fallback decisions of $\mathbf{P3}$, and the
network delivery controlled by $\mathbf{P4}$.
\textcolor{black}{
We therefore model edge caching and computation
as a multi-agent sequential decision problem
and use multi-agent reinforcement learning to learn the edge policies.
Each edge selects computation and cache-management
actions from its local observations, with the
resulting decisions constrained by content
availability and resource limits.
The state, action, reward, and policy-training
procedure are detailed in
Section~\ref{subsec:reform_p2_mdp}.} 

\subsection{P3: Request Association and Item-Level Fallback}
\label{subsec:p3_association}

Given the cache states $\mathbf{y}(\tau)$,
tile-generation decisions $\mathbf{x}(\tau)$,
and incoming user requests, $\mathbf{P3}$
selects one serving edge (anchor) per request
and a fallback source for each item unavailable
at that edge.

Let $e(u)$ denote the edge to which user $u$
is attached, and let
$\mathcal{S}^{\mathrm{anc}}_u(\tau)$
contain the eligible anchor edges, including
$e(u)$ and its eligible neighbors.
The binary variable $g_{i,u}(\tau)$
indicates whether edge $i$ is selected
as the anchor for user $u$.
For each candidate anchor $i$, let
$\mathcal{Q}_i
=\mathcal{E}^{\mathrm{nbr}}_i\cup\{o\}$
denote its fallback sources, and
$\varphi_{i,q,u,c}(\tau)\in\{0,1\}$
indicate whether source $q\in\mathcal{Q}_i$
supplies missing item $c$ directly to user $u$.

We define the estimated association cost
using the service time
$\widetilde{T}^{\mathrm{srv}}_{i,u,\tau}$,
edge-to-user distance $\widetilde{d}_{i,u}$,
and service energy
$\widetilde{E}^{\mathrm{srv}}_{i,u,\tau}$.
The request-coverage ratio
$\Gamma^{\mathrm{req}}_{i,u,\tau}$
and base-segment availability
$A_{i,m_{u,\tau}}(\tau)$ penalize
missing requested content, while selecting
a neighboring anchor incurs an additional
penalty. To account for the current
association load, let
$n^{\mathrm{anc}}_i(\tau)$ count the
requests already assigned to edge $i$
during epoch $\tau$.
The estimated association cost is 
\begin{equation}
\begin{aligned}
\widetilde{C}^{\mathrm{assoc}}_{i,u,\tau}
={}&
\omega_T\widetilde{T}^{\mathrm{srv}}_{i,u,\tau}
+\omega_D\widetilde{d}_{i,u}
+\omega_E\widetilde{E}^{\mathrm{srv}}_{i,u,\tau}
\\
&+\omega_M(1-\Gamma^{\mathrm{req}}_{i,u,\tau})
+\omega_B(1-A_{i,m_{u,\tau}}(\tau))
\\
&+\omega_R
\mathbb{I}\{i\in\mathcal{E}^{\mathrm{nbr}}_{e(u)}\}
+\omega_L n^{\mathrm{anc}}_i(\tau),
\end{aligned}
\label{eq:estimated_association_cost}
\end{equation}
where $\omega_{\bullet}\geq0$ are
weighting factors.

For an item unavailable at the selected
anchor, the fallback source is either
a neighboring edge that can supply the
item or the cloud origin.
Let $\widetilde{C}^{\mathrm{fetch}}_{q,u,c}(\tau)$
denote the estimated cost of transferring
item $c$ directly from source $q$ to user
$u$, accounting for the corresponding
transmission costs.
The fallback cost associated with anchor
$i$ is
\begin{equation}
\widetilde{C}^{\mathrm{fb}}_{i,u}(\tau)
=
\sum_{c\in\mathcal{R}_{u,\tau}}
\sum_{q\in\mathcal{Q}_i}
\varphi_{i,q,u,c}(\tau)
\widetilde{C}^{\mathrm{fetch}}_{q,u,c}(\tau).
\label{eq:pf_fallback_cost}
\end{equation}

For each arriving request, $\mathbf{P3}$
minimizes the weighted association and
fallback costs: 
\begin{subequations}
\label{eq:pf_p3_problem}
\begin{align}
\mathbf{P3}:\quad
&\min_{\mathbf{g},\boldsymbol{\varphi}}
\sum_{i\in\mathcal{S}^{\mathrm{anc}}_u(\tau)}
\Big[
\beta_{\mathrm{assoc}}g_{i,u}(\tau)
\widetilde{C}^{\mathrm{assoc}}_{i,u,\tau}
+\beta_{\mathrm{fb}}
\widetilde{C}^{\mathrm{fb}}_{i,u}(\tau)
\Big]
\label{eq:pf_p3_objective}
\\
\mathrm{s.t.}\quad
&
\sum_{i\in\mathcal{S}^{\mathrm{anc}}_u(\tau)}
g_{i,u}(\tau)=1,
\label{eq:pf_p3_association}
\\
&
\sum_{q\in\mathcal{Q}_i}
\varphi_{i,q,u,c}(\tau)
=g_{i,u}(\tau)(1-A_{i,c}(\tau)),
\label{eq:pf_p3_fallback}
\\
&
\varphi_{i,q,u,c}(\tau)
\leq A_{q,c}(\tau),
\quad q\in\mathcal{E}^{\mathrm{nbr}}_i,
\label{eq:pf_p3_availability}
\\
&
g_{i,u}(\tau),
\varphi_{i,q,u,c}(\tau)\in\{0,1\}.
\label{eq:pf_p3_binary}
\end{align}
\end{subequations}
where $\beta_{\mathrm{assoc}},\beta_{\mathrm{fb}}\geq 0$ weight the
association and fallback costs. Constraint~\eqref{eq:pf_p3_association}
assigns each request to exactly one anchor,
\eqref{eq:pf_p3_fallback} assigns exactly one fallback source to each item
that the selected anchor cannot supply and none otherwise,
\eqref{eq:pf_p3_availability} admits a neighboring edge as a source only if it
can supply the item, and \eqref{eq:pf_p3_binary} enforces binary decisions.
The cloud origin is always a feasible source because $A_{o,c}(\tau)=1$.

For given cost estimates and content availability, $\mathbf{P3}$ is a per-request binary linear optimization problem with fallback decisions that are separable across missing items for each candidate anchor. Requests are processed in arrival order using the current association load. This structure permits an exact solution for each request, with the derivation and computational complexity detailed in Section~S-II of the Supplementary Material. The selected sources generate delivery and fallback-fetch flows, whose routing and bandwidth allocation are determined by $\mathbf{P4}$.

\subsection{P4: Flow-Level Routing and Bandwidth Allocation}
\label{subsec:p4_routing_cc}

$\mathbf{P4}$ determines the routing and
bandwidth allocation of the push flows
generated by $\mathbf{P1}$ and the delivery
and fallback-fetch flows induced by
$\mathbf{P3}$. 
The active flow set is
$\mathcal{F}_{\tau}
=\mathcal{F}^{\mathrm{push}}_{\tau}
\cup\mathcal{F}^{\mathrm{fetch}}_{\tau}
\cup\mathcal{F}^{\mathrm{del}}_{\tau}$,
comprising proactive cloud-to-edge pushing,
cloud-to-user fallback fetching, and
edge-to-user delivery flows, respectively.
The corresponding traffic classes are
$\mathcal{K}
=\{\mathrm{push},\mathrm{fetch},\mathrm{del}\}$,
where $k(f)\in\mathcal{K}$ denotes the
class of flow $f$.

For each flow $f$ with source $s_f$ and
destination $d_f$, let
$\mathcal{P}_f=\mathcal{P}_{s_f,d_f}$
contain the $K_{\mathrm{path}}$ loop-free
candidate paths with the lowest accumulated
propagation delays.
For link $r\in\mathcal{A}^{e}$ and path
$p\in\mathcal{P}_f$, let
$\Lambda^f_{r,p}=\mathbb{I}\{r\in p\}$
denote the path-link incidence.
The binary variable $z_{f,p}(\tau)$
indicates whether flow $f$ uses path $p$,
yielding
$\chi_{r,f}(\tau)
=\sum_{p\in\mathcal{P}_f}
\Lambda^f_{r,p}z_{f,p}(\tau)$.

\textcolor{black}{
Using the available link capacities $C_r(\tau)$ defined
in Section~II-B, $\mathbf{P4}$ coordinates routing and
bandwidth allocation for concurrent push, fallback-fetch,
and delivery flows. The selected routes determine which
flows compete for capacity on each link, while the
bandwidth allocations determine their achievable
end-to-end transmission rates.
}
%
Routing and bandwidth allocation are coordinated by distributed controllers associated with the edge communities defined in Section~\ref{subsec:arch_content}. Each community has a controller responsible for its local links, while a separate controller manages the shared backbone. Each controller observes its assigned links and uses local network information to support route selection and allocate capacity among traffic classes. This organization enables local congestion management within communities while addressing intercommunity contention on shared backbone links.
Let $\zeta_r^k(\tau)>0$ denote the fraction
of link $r$'s capacity allocated to traffic
class $k$, with
$\sum_{k\in\mathcal{K}}\zeta_r^k(\tau)=1$.
The corresponding class bandwidth budget is
\begin{equation}
\widetilde{B}_r^k(\tau)
=
\zeta_r^k(\tau)C_r(\tau),
\quad k\in\mathcal{K}.
\label{eq:unified_class_bandwidth_budget}
\end{equation}

Let $\mathcal{F}_r^k(\tau)$ denote the
class-$k$ flows traversing link $r$,
i.e., those satisfying
$k(f)=k$ and $\chi_{r,f}(\tau)=1$.
Flows within each class share the
corresponding link budget equally.
The local bandwidth available to flow
$f\in\mathcal{F}_r^{k(f)}(\tau)$ is
\begin{equation}
W_{r,f}^{\mathrm{L}}(\tau)
=
\frac{\widetilde{B}_r^{k(f)}(\tau)}
{|\mathcal{F}_r^{k(f)}(\tau)|}.
\label{eq:unified_local_bandwidth_share}
\end{equation}
The end-to-end rate is determined by
the bottleneck link,
$W_f(\tau)=
\min_{r:\chi_{r,f}(\tau)=1}
W_{r,f}^{\mathrm{L}}(\tau)$.
Accordingly, the bandwidth allocated
on path $p$ is
$\xi_{f,p}(\tau)
=z_{f,p}(\tau)W_f(\tau)$.
Thus, the flow rates are determined
by the routing decisions $\mathbf{z}$
and class weights $\boldsymbol{\alpha}$.

The aggregate bandwidth allocated to
class $k$ on link $r$ is
$Y_r^k(\tau)
=\sum_{f\in\mathcal{F}_r^k(\tau)}
W_f(\tau)$.
Summing across classes gives the total
allocated rate
$Y_r(\tau)=\sum_{k\in\mathcal{K}}
Y_r^k(\tau)$.
The link-capacity constraint and
utilization are
\begin{equation}
Y_r(\tau)\le C_r(\tau),\quad
\vartheta_r(\tau)
=\frac{Y_r(\tau)}{C_r(\tau)+\epsilon},
\label{eq:unified_link_capacity_constraint}
\end{equation}
where $\epsilon>0$ avoids division by zero.

To characterize congestion, let
$D_r^{\mathrm{link}}(\tau)
=\sum_{f\in\mathcal{F}_{\tau}}
\chi_{r,f}(\tau)b_f$
denote the traffic volume offered to
link $r$ during epoch $\tau$.
The offered-load ratio is
$\Psi_r(\tau)
=D_r^{\mathrm{link}}(\tau)/
[C_r(\tau)\Delta t]$.
Unlike the allocated utilization
$\vartheta_r(\tau)$, which is bounded
by one, $\Psi_r(\tau)>1$ indicates
that the offered traffic exceeds the
link's transmission capacity within
the epoch, contributing to future backlog.

We define the flow utility to penalize
the QoE degradation
$\mathcal{L}^{\mathrm{QoE}}(\tau)$,
transmission energy
$E_f^{\mathrm{tx}}(\tau)$,
push-flow completion time
$T_f^{\mathrm{fct}}(\tau)$,
and link congestion through
$\Phi(\vartheta_r(\tau))$, where
$\Phi:[0,1]\rightarrow\mathbb{R}_{+}$
is a congestion penalty function.
The corresponding utility is
\begin{equation}
\begin{aligned}
U^{\mathrm{flow}}(\tau)
&={}-\beta_{\mathrm{QoE}}
\mathcal{L}^{\mathrm{QoE}}(\tau)
-\beta_{\mathrm{tx}}
\sum_{f\in\mathcal{F}_{\tau}}
E_f^{\mathrm{tx}}(\tau)\\
&-\beta_{\mathrm{push}}
\sum_{f\in\mathcal{F}^{\mathrm{push}}_{\tau}}
T_f^{\mathrm{fct}}(\tau)
-\beta_{\mathrm{cong}}
\sum_{r\in\mathcal{A}^{e}}
\Phi(\vartheta_r(\tau)),
\end{aligned}
\label{eq:flow_utility}
\end{equation}
where $\beta_{\bullet}\geq0$ are
nonnegative weighting factors.

Let $\mathbf{z}$ and $\boldsymbol{\alpha}$
collect the routing and traffic-class
bandwidth-share decisions, respectively,
over the control horizon $\mathcal{T}$.
$\mathbf{P4}$ maximizes the expected
aggregate flow utility:
\begin{subequations}
\label{eq:pf_p4_problem}
\begin{align}
&\max_{\mathbf{z},\boldsymbol{\zeta}}
\sum_{\tau\in\mathcal{T}}
\mathbb{E}[U^{\mathrm{flow}}(\tau)]
\label{eq:pf_p4_objective}
\\
\mathrm{s.t.}\quad
&
Y_r^k(\tau)
\leq\widetilde{B}_r^k(\tau),
\quad Y_r(\tau)\leq C_r(\tau),
\label{eq:pf_p4_capacity}
\\
&
\sum_{p\in\mathcal{P}_f}z_{f,p}(\tau)=1,
\quad z_{f,p}(\tau)\in\{0,1\},
\label{eq:pf_p4_path}
\\
&
\sum_{k\in\mathcal{K}}\zeta_r^k(\tau)=1,
\quad \zeta_r^k(\tau)>0.
\label{eq:pf_p4_bandwidth}
\end{align}
\end{subequations}
for all $r\in\mathcal{A}^{e}$,
$k\in\mathcal{K}$,
$f\in\mathcal{F}_{\tau}$,
$p\in\mathcal{P}_f$, and
$\tau\in\mathcal{T}$, as applicable.
The first constraints enforce the
class-level bandwidth budgets and total
link capacity. The subsequent constraints
assign each flow to exactly one path and
allocate each link's capacity among
traffic classes. The resulting flow rates
follow the equal-sharing and bottleneck
rules defined above.


\textcolor{black}{
$\mathbf{P4}$ is a stochastic sequential optimization
problem involving discrete path-selection and continuous
bandwidth-allocation decisions. It is coupled with
$\mathbf{P1}$--$\mathbf{P3}$ through shared network
resources and content-delivery outcomes. Push completion
affects future cache availability, while link backlogs
propagate the effects of transmission decisions across
epochs. We reformulate $\mathbf{P4}$ as a multi-agent
Markov decision process (MDP) and learn the controller
policies through decentralized policy-gradient learning.
The reformulation and learning procedure are detailed
in Section~\ref{subsec:reform_p4_mdp}.
}

\subsection{\textcolor{black}{Epoch-Level and Request-Level Coordination of P1--P4}}
\label{subsec:joint_decomposition}

\begin{figure}[t]
    \centering
    \includegraphics[width=\linewidth]{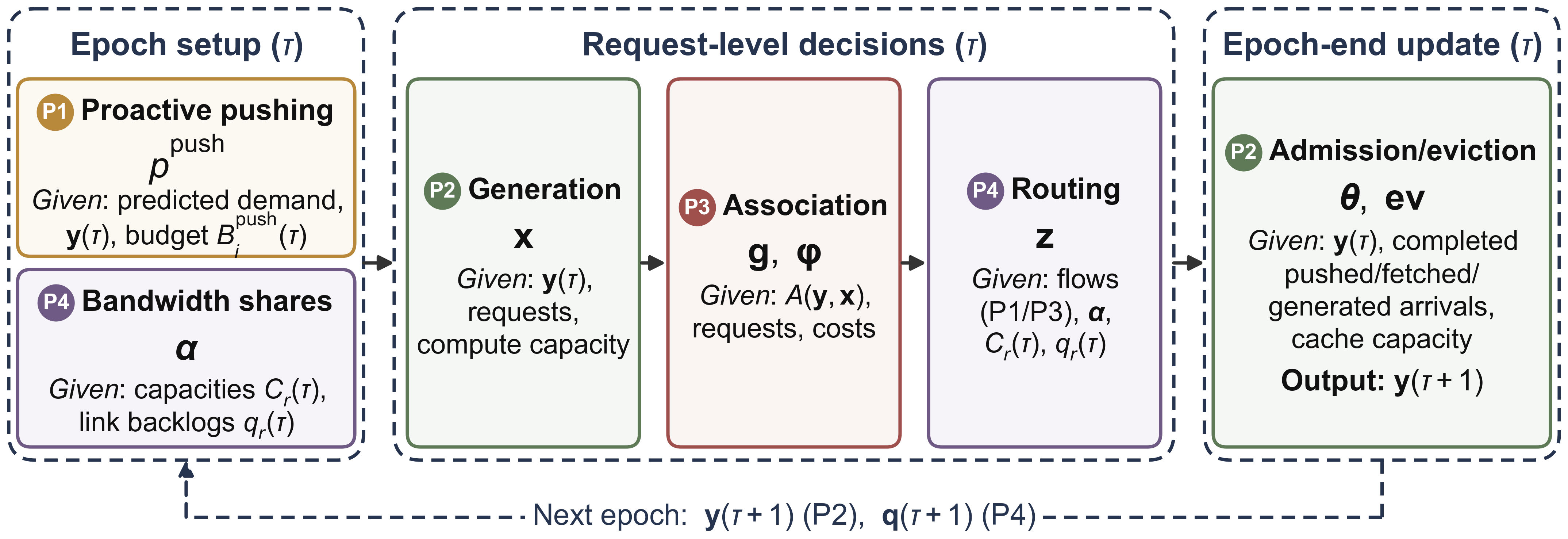}
    \caption{Coordination of $\mathbf{P1}$--$\mathbf{P4}$ within epoch $\tau$.}
    \label{fig:imcdn_two_timescale}
\end{figure}

The coordination of P1--P4 within each epoch is
illustrated in Fig.~\ref{fig:imcdn_two_timescale}.
At the beginning of epoch $\tau$, P1 selects proactive
pushes based on predicted demand and cache states,
while P4 determines traffic-class bandwidth shares.
As requests arrive, P2 controls feasible on-demand
tile generation, P3 selects serving edges and fallback
sources, and P4 routes the resulting flows.
At the epoch boundary, P2 updates cache admission
and eviction decisions according to~\eqref{eq:edge_cache_transition}, while
cache states and link backlogs carry over to the
next epoch.

\section{Multi-Agent Learning and Lifelong Adaptation}
\label{sec:problem_reformulation}

Unlike $\mathbf{P1}$ and $\mathbf{P3}$, which admit direct
solutions as described in Section~III, $\mathbf{P2}$ and
$\mathbf{P4}$ involve sequential decisions under uncertain
demand and network conditions. In $\mathbf{P2}$, caching
and computation decisions affect future content availability,
whereas in $\mathbf{P4}$, routing and bandwidth allocation
influence shared-link congestion and flow completion across
epochs. We formulate both problems as multi-agent Markov
decision processes and develop learning-based
policies for edge and network resource management.
To support adaptation under evolving workloads,
we integrate DDELLA, a distributed lifelong-learning
mechanism, into the learning-based solution of
$\mathbf{P2}$, enabling knowledge reuse among
edge servers. Finally, we describe the coordination of these mechanisms
within the overall ImCDN framework.

\subsection{Learning-Based Edge Caching, Computation,
and Lifelong Adaptation}
\label{subsec:reform_p2_mdp}

\subsubsection{Multi-Agent MDP Formulation of P2}

$\mathbf{P2}$ involves sequential decisions under uncertain
future demand, as caching and computation affect content
availability across epochs. We formulate it as a multi-agent
MDP with one agent per edge server,
$\mathcal{M}^{\mathrm{P2}}=
(\{\mathcal{O}^{\mathrm{P2}}_i\},
\{\mathcal{A}^{\mathrm{P2}}_i\},
\mathcal{P}^{\mathrm{P2}},R^{\mathrm{P2}},\gamma)$,
where $\mathcal{O}^{\mathrm{P2}}_i$ and
$\mathcal{A}^{\mathrm{P2}}_i$ denote the local observation
and action spaces of edge $i$, respectively.
The transition kernel $\mathcal{P}^{\mathrm{P2}}$ captures
cache-state evolution and changing requests,
$R^{\mathrm{P2}}$ is the reward defined below, and
$\gamma\in(0,1)$ is the discount factor.

Each edge observes resource utilization and demand
indicators, together with Top-$K$ popularity profiles
of videos, segments, and tiles:
\begin{equation}
\begin{aligned}
o_i^{\mathrm{P2}}(\tau)
&=
\big[
\mathbf{s}^{\mathrm{sh}}_i,\
\mathbf{p}^{\mathrm{vid}}_i,\
\mathbf{p}^{\mathrm{seg}}_i,\
\mathbf{p}^{\mathrm{tile}}_i
\big],\\
\mathbf{s}^{\mathrm{sh}}_i
&=
\big[
u^{\mathrm{seg}}_i,\
u^{\mathrm{tile}}_i,\
u^{\mathrm{comp}}_i,\
p^{\mathrm{req}}_i,\
p^{\mathrm{churn}}_i,\
p^{\mathrm{near}}_i
\big],
\end{aligned}
\label{eq:reform_p2_observation}
\end{equation}
where $u^{\mathrm{seg}}_i,u^{\mathrm{tile}}_i,
u^{\mathrm{comp}}_i$ denote segment-cache,
tile-cache, and computation utilization, respectively,
and $p^{\mathrm{req}}_i,p^{\mathrm{churn}}_i,
p^{\mathrm{near}}_i$ represent request, cache-churn,
and Near-tile pressures.

Directly learning high-dimensional binary caching and
computation decisions is impractical because candidate
sets vary across epochs and resource constraints must
be satisfied. Instead, each agent produces a six-dimensional continuous action:
\begin{equation}
\begin{aligned}
a_i^{\mathrm{P2}}(\tau)
=
\big[
&\rho_i^{\mathrm{comp}}(\tau),\
w_i^{\mathrm{pop}}(\tau),\
w_i^{\mathrm{size}}(\tau),\\
&w_i^{\mathrm{cost}}(\tau),\
\lambda_i^{\mathrm{tc}}(\tau),\
o_i^{\mathrm{tgt}}(\tau)
\big]\in(0,1)^6,
\end{aligned}
\label{eq:reform_p2_action_semantics}
\end{equation}
where $\rho_i^{\mathrm{comp}}$ is the fraction of
computing capacity allocated to transcoding.
$w_i^{\mathrm{pop}}$, $w_i^{\mathrm{size}}$, and
$w_i^{\mathrm{cost}}$ weight the predicted popularity,
size, and external retrieval cost of cached items,
respectively. $\lambda_i^{\mathrm{tc}}$ is the
minimum normalized request-popularity threshold
for transcoding, and $o_i^{\mathrm{tgt}}$ specifies
the target cache-occupancy ratio.

A deterministic decoder maps these parameters to
feasible computation, cache-admission, and eviction
decisions. The effective transcoding budget is
$\widehat{C}^{\mathrm{comp}}_i(\tau)
=\rho_i^{\mathrm{comp}}(\tau)C^{\mathrm{comp}}_i(\tau)$,
and an eligible missing tile is transcoded only if
its recent request popularity exceeds
$\lambda_i^{\mathrm{tc}}(\tau)$.
The remaining weights determine the item score
\begin{equation}
\mathrm{score}_i(c)
=
w_i^{\mathrm{pop}}\hat{p}(c)
-
w_i^{\mathrm{size}}\mathrm{size}(c)
+
w_i^{\mathrm{cost}}\mathrm{cost}(c),
\label{eq:reform_p2_admission_score}
\end{equation}
where $\hat{p}(c)$ is the estimated item popularity,
and $\mathrm{size}(c)$ and $\mathrm{cost}(c)$ are
the normalized item size and external retrieval cost.
The decoder admits the highest-scored eligible arrivals
within the available capacity and evicts the
lowest-scored resident items to reach the target
occupancy $o_i^{\mathrm{tgt}}(\tau)$.
This learned ranking replaces the default eviction
rule~\eqref{eq:edge_eviction_score} while enforcing
the resource and content-feasibility constraints.

The state evolves according to the cache
transition~\eqref{eq:edge_cache_transition} and
the subsequent request process.
Each edge receives the utility-based reward
$R_i^{\mathrm{P2}}(\tau)=U_i^{\mathrm{edge}}(\tau)$,
defined in~\eqref{eq:pf_edge_utility}.
We adopt multi-agent proximal policy optimization (MAPPO) \cite{yu2022surprising} to learn the edge caching and computation policies.
In the single-task setting, edge agents share actor
parameters, with the joint policy
$\pi_{\theta}(\mathbf{a}^{\mathrm{P2}}
\mid\mathbf{o}^{\mathrm{P2}})
=\prod_{i\in\mathcal{E}}
\pi_{\theta}(a_i^{\mathrm{P2}}
\mid o_i^{\mathrm{P2}})$.
The actor comprises three branches controlling the
computation budget, item-scoring weights, and
transcoding threshold and cache-occupancy target.
Following centralized training and decentralized
execution (CTDE), a centralized critic uses the
joint edge state and aggregate reward during training,
while each actor selects actions based only on
its local observation. The learning objective is
\begin{equation}
\max_{\theta}\
\mathbb{E}_{\pi_{\theta}}
\Bigg[
\sum_{\tau\in\mathcal{T}}
\gamma^{\tau-1}
\sum_{i\in\mathcal{E}}
R_i^{\mathrm{P2}}(\tau)
\Bigg].
\label{eq:reform_p2_mappo_objective}
\end{equation}

While MAPPO enables adaptation to the current workload,
changes in content demand and resource conditions may
degrade previously learned policies. To support knowledge
retention and reuse across such changes, we integrate
DDELLA into the MAPPO-based solution of $\mathbf{P2}$.

\subsubsection{Distributed Lifelong Learning with DDELLA}
\label{subsec:reform_ddella}

\textcolor{black}{
The MAPPO-based approach described above learns caching
and computation policies under the workload and resource
conditions encountered during training. However, changes
in content popularity, viewport demand, and resource
utilization may reduce the effectiveness of previously
learned policies. Moreover, edge servers in different
communities may experience distinct workload conditions
simultaneously.}
\textcolor{black}{Lifelong learning retains and reuses such experience, but existing
methods are not suitable for a distributed edge network. ELLA~\cite{ruvolo2013ella} and
PG-ELLA~\cite{ammar2014pgella} maintain a single shared knowledge basis for one
learner, so applying them across edges requires a central server that
collects the parameters of every edge. CoLLA~\cite{rostami2018colla} shares
knowledge bases without a server, but it targets linear supervised models and
enforces consensus through ADMM dual updates, which become impractical at the
scale of a deep learning network.}

To address these limitations, we develop DDELLA,
a distributed lifelong-learning mechanism for
adaptive edge caching and computation across
heterogeneous CDN communities. Each edge maintains
a local knowledge base that is exchanged only with
neighboring edges within its community, enabling
decentralized knowledge reuse while preserving
edge-specific adaptation.
DDELLA combines local task-code optimization with
community-coordinated knowledge-basis updates.
To make these updates computationally tractable
for deep actor networks, we derive a row-wise
solution under a diagonal-curvature approximation
and employ ordered block-coordinate updates for
distributed coordination. Following a task change
and local policy adaptation, reconstructed knowledge
is partially incorporated into the actor parameters,
facilitating knowledge retention and reuse without
overriding the locally adapted policy.


Formally, DDELLA maintains edge-specific actor
parameters, partitioned as
$\theta_i=[\theta_i^{\mathrm{loc}},
\theta_i^{\mathrm{LL}}]$,
where $\theta_i^{\mathrm{loc}}$ is adapted only by
MAPPO and $\theta_i^{\mathrm{LL}}$ is represented
through a local knowledge base
$L_i\in\mathbb{R}^{d\times K}$ and a task-specific
coefficient vector $s_i\in\mathbb{R}^{K}$.
Here, $d$ is the number of controlled actor
parameters, and $K$ is the number of reusable
basis components. The corresponding parameter
reconstruction is
$\widetilde{\theta}_i^{\mathrm{LL}}=L_i s_i$.
%
%
%
\textcolor{black}{To enable distributed knowledge sharing, each edge exchanges its knowledge
base $L_i$ only with neighboring edges in the same community, denoted by
$\mathcal{N}_i$. Task-specific codes and curvature statistics remain local,
allowing knowledge reuse while preserving local adaptation.}



Let $\widehat{\theta}_{i,m}^{\mathrm{LL}}$
and $H_{i,m}$ denote the actor parameters obtained
through local MAPPO and their curvature estimate
for task $m$, respectively. For the $T_i$ tasks
stored at edge $i$, DDELLA jointly optimizes
the knowledge bases and sparse task codes:
\begin{align}
&\min_{\{L_i,s_{i,m}\}}
\sum_{i\in\mathcal{E}}
\Bigg[
\frac{1}{T_i}\sum_{m=1}^{T_i}
\Big(
\big\|
\widehat{\theta}_{i,m}^{\mathrm{LL}}
-L_i s_{i,m}
\big\|_{H_{i,m}}^2
\nonumber\\
&
+\mu_1\|s_{i,m}\|_1
\Big)
+\mu_2\|L_i\|_F^2
+\frac{\lambda_{\mathrm{c}}}{2}
\sum_{j\in\mathcal{N}_i}
\|L_i-L_j\|_F^2
\Bigg].
\label{eq:ddella_objective}
\end{align}
where the first term minimizes
the curvature-weighted reconstruction error
of the locally learned actor parameters.
The second promotes sparse task representations
through $\ell_1$ regularization, while the third
controls the magnitude of the knowledge base
through Frobenius regularization.
The fourth term encourages agreement among neighboring
knowledge bases, with $\lambda_{\mathrm{c}}$
controlling the degree of community-level
knowledge sharing.

For the given knowledge bases, task-code updates are
independent across edges and tasks. The current
task code at edge $i$ is obtained by solving
\begin{equation}
s_i^{\star}(\tau)
=
\arg\min_{s}
\big\|
\widehat{\theta}_i^{\mathrm{LL}}(\tau)
-L_i(\tau)s
\big\|_{H_i(\tau)}^2
+\mu_1\|s\|_1.
\label{eq:p2_life_code_update}
\end{equation}
Previously encountered tasks are initialized from
their stored codes, while unseen tasks use zero
initialization. Task codes are never exchanged.

For the given task codes,~\eqref{eq:ddella_objective}
is quadratic in the knowledge bases.
Under the diagonal-curvature approximation
$H_{i,m}=\operatorname{diag}(h_{i,m})$,
the update separates across the $d$ parameter
rows of each knowledge base.
Let $\boldsymbol{\ell}_{i,p}\in\mathbb{R}^{K}$
denote row $p$ of $L_i$. Its conditional objective is
\begin{equation}
\begin{aligned}
J_{i,p}
=
&\frac{1}{T_i}\sum_{m=1}^{T_i}
h_{i,m,p}
\big(
\widehat{\theta}_{i,m,p}^{\mathrm{LL}}
-\boldsymbol{\ell}_{i,p}^{\top}s_{i,m}
\big)^2
\\
&+\mu_2\|\boldsymbol{\ell}_{i,p}\|^2
+\lambda_{\mathrm{c}}
\sum_{j\in\mathcal{N}_i}
\|\boldsymbol{\ell}_{i,p}
-\boldsymbol{\ell}_{j,p}\|^2.
\end{aligned}
\label{eq:ddella_row_objective}
\end{equation}
The consensus coefficient is
$\lambda_{\mathrm{c}}$ because each undirected
neighbor pair appears twice in the global
objective~\eqref{eq:ddella_objective}.
Setting the gradient to zero yields
\begin{equation}
\begin{aligned}
\boldsymbol{\ell}_{i,p}
=
&\Bigg(
\frac{1}{T_i}\boldsymbol{A}_{i,p}
+
(\lambda_{\mathrm{c}}|\mathcal{N}_i|+\mu_2)
\boldsymbol{I}_{K}
\Bigg)^{-1}
\\
&\quad\times
\Bigg(
\frac{1}{T_i}\boldsymbol{b}_{i,p}
+
\lambda_{\mathrm{c}}
\sum_{j\in\mathcal{N}_i}
\boldsymbol{\ell}_{j,p}
\Bigg),
\end{aligned}
\label{eq:ddella_consensus_update}
\end{equation}
where
\begin{equation}
\begin{aligned}
\boldsymbol{A}_{i,p}&=\sum_{m=1}^{T_i} h_{i,m,p}\,s_{i,m}s_{i,m}^{\top}\in\mathbb{R}^{K\times K},\\
\boldsymbol{b}_{i,p}&=\sum_{m=1}^{T_i} h_{i,m,p}\,\widehat{\theta}^{\mathrm{LL}}_{i,m,p}\,s_{i,m}\in\mathbb{R}^{K}
\end{aligned}
\label{eq:rowstats}
\end{equation}
are the row-wise sufficient statistics accumulated over the $T_i$ stored tasks.
For given task codes and neighboring knowledge bases,
the diagonal-curvature approximation decomposes each
edge's knowledge-base update into $d$ independent
$K$-dimensional linear systems.
\textcolor{black}{
Section~S-V of the Supplementary Material establishes
the equivalence of this row-wise solution to the
corresponding full Kronecker formulation.}
This reduces the computational complexity per
knowledge-base update from $\mathcal{O}((dK)^3)$
to $\mathcal{O}(dK^3)$.
Task codes and neighboring knowledge bases are
updated iteratively through the distributed
learning procedure described below.

We implement the knowledge-base update using
ordered block-coordinate sweeps within each community.
Each edge updates its basis using
\eqref{eq:ddella_consensus_update} and the latest
neighboring bases, then shares the updated basis.
Different communities operate in parallel.
For fixed task codes and $\mu_2>0$, the
knowledge-base subproblem is strongly convex,
and repeated exact block updates converge to its
unique minimizer. In practice, only $R$ sweeps
are performed to limit communication and computation.

After a task switch, each edge first adapts
its actor through local MAPPO and then reconstructs
the controlled parameters using the updated
knowledge base and task code. The reconstruction
is incorporated through
\begin{equation}
\theta_i^{\mathrm{LL}}
\leftarrow
(1-\alpha)\widehat{\theta}_i^{\mathrm{LL}}
+\alpha L_i s_i^{\star},
\qquad \alpha\in(0,1].
\label{eq:ddella_blend}
\end{equation}
The blending factor $\alpha$ controls the
contribution of retained knowledge relative
to the locally adapted policy, reducing the
effect of inaccurate reconstructions.

\subsection{Multi-Agent Routing and Bandwidth Allocation}
\label{subsec:reform_p4_mdp}

$\mathbf{P4}$ involves discrete path selection and
continuous bandwidth allocation, coupled through
shared-link capacity and congestion across epochs.
We reformulate it as a multi-agent MDP with one
controller group per edge community and one for
the shared backbone:
$\mathcal{M}^{\mathrm{P4}}=
(\{\mathcal{O}^{\mathrm{P4}}_g\},
\{\mathcal{A}^{\mathrm{P4}}_g\},
\mathcal{P}^{\mathrm{P4}},R^{\mathrm{P4}},\gamma)$,
where $\mathcal{O}^{\mathrm{P4}}_g$ and
$\mathcal{A}^{\mathrm{P4}}_g$ denote the local observation
and action spaces of controller group $g$, respectively.
Each group observes its hosted links and determines
their routing scores and bandwidth shares.
The transition kernel $\mathcal{P}^{\mathrm{P4}}$
captures the evolution of network queues and traffic
conditions, $R^{\mathrm{P4}}$ is the per-epoch
flow utility defined below, and $\gamma\in(0,1)$
is the discount factor.

Each controller observes the following features for
every hosted link $r$:
\begin{align}
&o^{\mathrm{link}}_{r}(\tau)
=
\big[
\Psi_r(\tau-1),\
[\Psi_r(\tau-1)-1]^{+},\
\frac{C_r(\tau)}{C_{\max}},\
\nonumber\\
&\quad
\frac{\delta_r}{\delta_{\max}},\
\mathbb{I}\{r\in\mathcal{A}^{e}_{\mathrm{bb}}\},\
\big(\Psi^{k}_r(\tau-1)\big)_{k\in\mathcal{K}}
\big],
\label{eq:reform_p4_link_observation}
\end{align}
where $\Psi_r(\tau-1)$ is the previous-epoch
offered-load ratio, and $[\Psi_r(\tau-1)-1]^+$
measures the offered load exceeding the link's
available transmission capacity.
The terms $C_r(\tau)/C_{\max}$ and
$\delta_r/\delta_{\max}$ represent the normalized
available link capacity and propagation delay,
respectively, where $C_{\max}$ and $\delta_{\max}$
are their maximum values across the network.
The indicator
$\mathbb{I}\{r\in\mathcal{A}^{e}_{\mathrm{bb}}\}$ identifies backbone links.
Finally, $\Psi^k_r(\tau-1)$ denotes the
previous-epoch offered-load ratio of traffic
class $k$, where
$\Psi^{k}_r(\tau)
=
\sum_{f\in\mathcal{F}^k_r(\tau)}
\chi_{r,f}(\tau)b_f/
(C_r(\tau)\Delta t)$.
These observations capture link characteristics,
congestion, and traffic-class demand for
routing and bandwidth allocation.

Each controller employs two policy heads for
routing and bandwidth allocation.
The routing head produces a scalar link score
$\ell^{\mathrm{rt}}_r(\tau)$, which is advertised
to the source-side path selectors.
For candidate path $p\in\mathcal{P}_f$,
the aggregate path score is
\begin{equation}
L^{\mathrm{rt}}_{f,p}(\tau)
=
\sum_{r\in\widetilde{\mathcal{A}}}
\Lambda^f_{r,p}
\ell^{\mathrm{rt}}_r(\tau).
\label{eq:reform_p4_path_logit}
\end{equation}
During training, paths are sampled according to
$\pi^{\mathrm{rt}}(p\mid f,\tau)
\propto\exp(L^{\mathrm{rt}}_{f,p}(\tau))$.
During execution, the highest-scoring path is
selected, determining $z_{f,p}(\tau)$.

A candidate path may traverse links managed by
different controller groups. Each group advertises
only the learned scores of its hosted links,
allowing source-side path selection through
\eqref{eq:reform_p4_path_logit} without exchanging
local observations, policy parameters, or gradients.
Each link is scored once per epoch, and its score
can be reused across multiple candidate paths.

The bandwidth-allocation head uses the same
link observation to produce three positive
concentration parameters, one for each traffic class.
These parameterize a Dirichlet distribution over
the bandwidth shares $\boldsymbol{\zeta}_r(\tau)$,
ensuring that $\zeta_r^k(\tau)>0$ and
$\sum_{k\in\mathcal{K}}\zeta_r^k(\tau)=1$.
The resulting class budgets follow
\eqref{eq:unified_class_bandwidth_budget},
with equal sharing among flows of the same class
and end-to-end rates limited by path bottlenecks.

Network-state evolution follows the link-capacity
constraints~\eqref{eq:unified_link_capacity_constraint}
and the queue transition
\begin{equation}
q_r(\tau+1)
=
\big[
q_r(\tau)
+
D_r^{\mathrm{link}}(\tau)
-
Y_r(\tau)\Delta t
\big]^{+},
\label{eq:reform_p4_queue_transition}
\end{equation}
where $q_r(\tau)$ is the queued data volume at the
beginning of epoch $\tau$,
$D_r^{\mathrm{link}}(\tau)$ is the traffic volume
offered to link $r$ during the epoch,
and $Y_r(\tau)$ is its aggregate allocated
transmission rate. Thus, $Y_r(\tau)\Delta t$
represents the transmission service over the epoch,
where $\Delta t$ is the epoch duration, and
$[x]^+=\max\{x,0\}$ ensures a nonnegative backlog.
The per-epoch reward is the flow utility defined
in~\eqref{eq:flow_utility},
$R^{\mathrm{P4}}(\tau)=U^{\mathrm{flow}}(\tau)$.

The controller policies are trained through
decentralized policy-gradient updates using
group-local credit signals and baselines.
Routing feedback accounts for link utilization
and completion times of paths traversing the
group's links, while bandwidth-allocation feedback
reflects class-specific flow completion times.
Each group maintains its own policy parameters,
shared across its hosted links. Execution relies
only on local link observations and advertised
link scores, without centralizing controller
policies or observations.

\subsection{Joint Control and Lifelong Learning Procedure}
\label{subsec:reform_algorithms}

\begin{figure}[t]
    \centering
    \includegraphics[width=\linewidth]
    {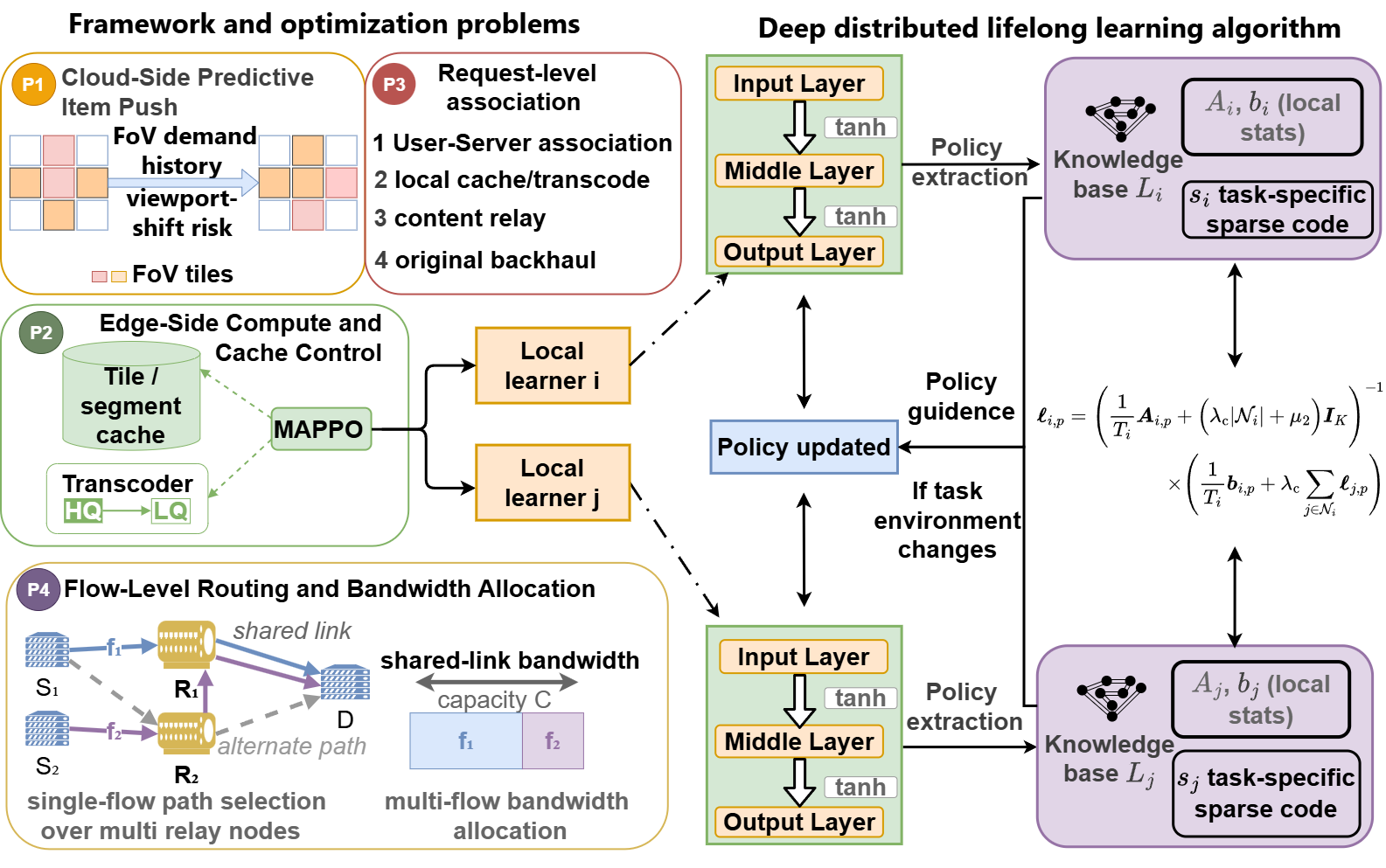}
    \caption{Control framework of ImCDN with DDELLA.  }
    \label{fig:cdn_framework}
\end{figure}

The execution of $\mathbf{P1}$--$\mathbf{P4}$ follows
the coordination procedure described in
Section~\ref{subsec:joint_decomposition}.
Delivery and network outcomes provide feedback for
updating the learned $\mathbf{P2}$ and $\mathbf{P4}$
policies.
DDELLA operates at the learning-update timescale,
once per MAPPO batch. Following local policy adaptation,
each edge updates its task representation and
knowledge-base statistics. Edges within each community
exchange knowledge bases and perform $R$ consensus sweeps.
After a task switch, retained knowledge is reconstructed
and blended into the locally adapted actor through
\eqref{eq:ddella_blend}. Algorithm~1 summarizes the
procedure, which enables knowledge reuse without
exchanging task-specific codes, curvature statistics,
or policy parameters.

\begin{algorithm}[t]
\caption{DDELLA Distributed Lifelong Learning for $\mathbf{P2}$}
\label{alg:ddella}
\footnotesize
\begin{algorithmic}[1]
\REQUIRE Per-edge knowledge bases $\{L_i\}$ and row-wise statistics
$\{(\boldsymbol{A}_{i,p},\boldsymbol{b}_{i,p})\}$, locally stored task
codes, community-neighbor sets $\{\mathcal{N}_i\}$, and task schedule.
\ENSURE Updated knowledge bases, task records, and policy parameters.

\FOR{each knowledge-update step (one MAPPO batch)}

  \STATE \textbf{Act and adapt.} Each edge $i$ runs
 over the batch and updates its actor
  and critic by MAPPO, obtaining
  $\widehat{\theta}^{\mathrm{LL}}_i$ and diagonal curvature $H_i$.

  \STATE \textbf{Refine locally.} Initialise $s_i$ from the locally
  stored code of the current task, or from zero if the task is unseen;
  solve~\eqref{eq:p2_life_code_update} for $s_i^{\star}$ and update its
  contribution to
  $(\boldsymbol{A}_{i,p},\boldsymbol{b}_{i,p})$
  by~\eqref{eq:rowstats}.

  \STATE \textbf{Share.} Each edge sends its current $L_i$ to
  $\mathcal{N}_i$; task codes, adapted parameters, curvature, and
  row-wise statistics remain local.

  \FOR{$r=1,\dots,R$}

    \STATE In each community, visit the edges in a fixed order. Each
    edge updates every row of its $L_i$ by
    \eqref{eq:ddella_consensus_update} using the most recently received
    neighbor bases, and then advertises the updated $L_i$.

  \ENDFOR

  \FOR{each edge $i$ in the first batch after a task switch}

    \STATE \textbf{Write back.} Re-solve $s_i^{\star}$ against the
    updated $L_i$, refresh its row-statistic contribution, and inject
    the reconstruction into the actor through
    \eqref{eq:ddella_blend}. This is the only DDELLA knowledge
    write-back to the actor.

  \ENDFOR

  \STATE \textbf{Store.} Each edge stores its final $s_i^{\star}$ and
  task record locally; the code is never transmitted.

\ENDFOR
\end{algorithmic}
\end{algorithm}

\section{Simulation Results}
\label{sec:results}

We evaluate ImCDN through two sets of simulations
using a heterogeneous multi-community network.
Part I evaluates the benefits of coordinating
content provisioning, edge caching and computation,
request association, and network delivery through
$\mathbf{P1}$--$\mathbf{P4}$.
Part II evaluates DDELLA under changing workloads,
focusing on knowledge transfer, retention, and overhead.

\subsection{Simulation Setup and Baselines}

The simulated network comprises one cloud origin,
nine edge servers, 50 relay nodes, and 400 users
distributed over a $100\times100$ km area.
Nodes are connected using a $k$-nearest-neighbor
topology with $k=5$, and all push, fetch, and
delivery flows share the same network capacity.
The workload uses ten tiled $360^\circ$ videos
from the 360VidStr dataset \cite{360vidstr_dataset_github_2021}, with a
$100^\circ\times100^\circ$ viewport.
Each one-second segment includes a 12 Mbps
panoramic base layer and enhancement tiles of
1.2 and 0.8 Mbit for Top and Near quality,
respectively. 
The edge servers are organized into three
communities, each containing three edges. The number of users per community, request rates, cache and computing capacity, and content popularity are described in Table~I.

Part I compares the conference baseline,
denoted by P2-VTC \cite{ourconf}, with three progressive
configurations: P1P2, P1P2P3, and P1P2P3P4.
The baseline learns edge caching and computation using a shared-actor MAPPO with a centralized critic while using predefined pushing and association
rules and shortest-path routing.
We further evaluate each mechanism against established
alternatives: history-based pushing and
expected-distortion-reduction (EDR) ranking~\cite{maniotis2022tile}
for $\mathbf{P1}$, least recently used (LRU) and
least frequently used (LFU) cache replacement for
$\mathbf{P2}$, nearest-edge association and
Polygon DRA~\cite{10620401} for $\mathbf{P3}$,
and shortest-path routing (OSPF) and constrained
shortest path first (CSPF) for $\mathbf{P4}$.
We also consider two ablations: fixed traffic-class
bandwidth reservations (HR) and disabled
inter-edge retrieval (NR).

Part II evaluates DDELLA against centralized
lifelong learning (Central LL), sequential
fine-tuning (Warm Transfer), and independent
reinitialization (Cold Start).
The routing and bandwidth policies learned
in Part I are held fixed to isolate adaptation
of $\mathbf{P2}$.
Part II uses edge-specific
actors and local critics. DDELLA operates on all three
fully connected layers of the P2 actor.

\begin{table}[t]
\centering
\caption{Simulation settings and parameters.}
\label{tab:setup}
\renewcommand{\arraystretch}{1.12}
\footnotesize
\setlength{\tabcolsep}{3pt}
\begin{tabular}{@{}p{0.47\columnwidth}p{0.46\columnwidth}@{}}
\hline
\multicolumn{2}{@{}l}{\textbf{Community configuration}}\\
\hline
Community & $C_0$ / $C_1$ / $C_2$\\
Cache and compute multiplier & $0.4$ / $1.0$ / $2.5$\\
User population (approx.) & $66.7$ / $133.3$ / $200.0$\\
User request rate & $1.00$ / $0.55$ / $0.25$\\
Active users (approx.) & $70$ / $76$ / $50.0$\\
Zipf popularity exponent & $2.5$ / $1.2$ / $0.6$\\
\hline
\multicolumn{2}{@{}l}{\textbf{Network and workload}}\\
\hline
Backbone / access capacity scale & $0.2$ / $1.35$\\
Segment duration $\Delta t$ & $1$~s\\
Base / \textsf{Top} / \textsf{Near} data & $12$~Mbps / $1.2$ / $0.8$~Mbit\\
Segment / tile cache per edge & $0.175$ / $0.35$~GB before scaling\\
Retention window & $30$ epochs\\
Partial-quality credit $\rho_{\mathrm{q}}$ & $0.8$\\
\hline
\multicolumn{2}{@{}l}{\textbf{Control configuration}}\\
\hline
$\mathbf{P1}$ push planner & DP knapsack, lookahead $L=3$\\
Size unit for push $\Delta_b$ & $0.1$~Mbit \\
$\mathbf{P2}$ edge controller & MAPPO, batch size $8$\\
Entropy coefficient & $0.05$\\
Actor / critic learning rate & $10^{-3}$ / $10^{-3}$\\
$\mathbf{P3}$ association & Score-based, per request\\
$\mathbf{P4}$ routing / bandwidth & $K_{\mathrm{path}}=25$, WPS, Dirichlet head\\
Class priors (delivery/fetch/push) & $0.2$ / $0.6$ / $1.0$\\
Routing / bandwidth learning rate & $10^{-3}$ / $10^{-2}$\\
\hline
\end{tabular}
\end{table}

\subsection{Coordinated Content Provisioning and Network Delivery}
\label{subsec:part1}

Fig.~4 and Table~II show the progressive benefits
of integrating $\mathbf{P1}$, $\mathbf{P3}$, and
$\mathbf{P4}$ into the P2-VTC. Predictive pushing
improves content availability, content-aware association
increases edge-assisted delivery, and adaptive routing
and bandwidth allocation improve transmission efficiency.
Relative to the \textcolor{black}{P2-VTC baseline}, the complete framework reduces origin
traffic by 51\%, 62\%, and 52\% in $C_0$, $C_1$, and
$C_2$, respectively. Request completion times decrease
from 0.303 to 0.140~s, 0.286 to 0.168~s, and
0.327 to 0.155~s, respectively.

Fig.~5 isolates the contribution of each mechanism
through controlled comparisons. Relative to
history-based pushing, $\mathbf{P1}$ increases the
edge-assisted hit rate by 31\% and reduces the
QoE penalty, origin traffic, and completion time
by 45\%, 39\%, and 38\%, respectively.
Since both methods use the same viewport observations,
these gains reflect optimized content selection rather
than differences in demand information.
EDR prioritizes content based on predicted request
probability and expected distortion reduction, using
the same candidate set, push budgets, and knapsack
solver as $\mathbf{P1}$. By additionally accounting
for short-term viewport-demand variations and
estimated transfer costs, $\mathbf{P1}$ achieves
further improvements of 2--5\% over EDR.

For $\mathbf{P2}$, learned cache management increases
the hit rate by 30\% and 50\% relative to LRU and
LFU, respectively, through demand-adaptive content
retention. Content-aware association $\mathbf{P3}$
increases the hit rate by 13\% and reduces origin
traffic by 21\% relative to nearest-edge association.
Compared with DRA~\cite{10620401}, which selects
servers based on delay, bandwidth, and computing
resources, $\mathbf{P3}$ improves the edge-assisted
hit rate by 9\% and reduces origin traffic by 16\%,
at the cost of 3\% longer completion time.
These gains arise from explicitly accounting for
requested-content availability and fallback retrieval
costs, although the selected edge may not provide
the shortest transfer time.

For $\mathbf{P4}$, learned routing and bandwidth
allocation reduce the QoE penalty and completion
time by 56\% and 37\%, respectively, relative to
OSPF. In our implementation, OSPF selects
minimum-propagation-delay paths without considering
traffic load, concentrating concurrent flows on
shared backbone links and increasing congestion.
CSPF excludes capacity-infeasible links, achieving
a higher edge-assisted hit rate than OSPF
(0.739 versus 0.637), but does not coordinate
contention among concurrent flows or adapt
bandwidth allocation to traffic demand.
Compared with CSPF, $\mathbf{P4}$ further improves
the hit rate by 4\% and reduces completion time
by 18\%. These results show that capacity-aware
routing improves content availability, while jointly
adapting routing and traffic-class bandwidth shares
further reduces delivery delays and supports
subsequent content availability.

The QoE decomposition in Fig.~6(a) further
distinguishes these contributions.
Predictive pushing primarily reduces deadline
violations, decreasing the overtime penalty
from 3.63 to 0.51. Improved edge-delivered
viewport quality accounts for 43\% of the QoE
reduction introduced by $\mathbf{P3}$, whereas
waiting-time reduction contributes 60\% of the
improvement from $\mathbf{P4}$.
The ablations reveal complementary limitations:
HR experiences completion times of approximately
0.74--0.76~s because fixed bandwidth reservations
cannot adapt to traffic demand, while NR suffers
from reduced content availability, particularly
in resource-constrained communities.
For example, NR achieves a hit rate of only
0.187 in $C_0$, compared with 0.661 under the
complete framework.

Table~II also highlights the effects of community
heterogeneity. Despite its limited resources,
$C_0$ achieves the shortest completion time
(0.140~s) under the complete framework, partly
because its concentrated content demand reduces
the required data volume. However, its
edge-delivered quality score is lower than those
of $C_1$ and $C_2$. Community $C_1$ experiences
greater network contention, whereas $C_2$
benefits from higher resource provisioning
despite its flatter popularity distribution.
These results show that delivery performance
depends jointly on resource availability,
demand concentration, and network contention.

Finally, Figs.~6(b) and 6(c) illustrate three phases in
the evolution of bandwidth allocation and network load.
During \emph{Phase~1}, frequent cache misses favor
bandwidth allocation to fetching and proactive pushing
over edge delivery.
During \emph{Phase~2}, improved cache availability
shifts bandwidth toward edge-to-user delivery,
reducing peak offered load in $C_0$, $C_1$, and
the shared backbone.
During \emph{Phase~3}, the cache hit rate stabilizes,
and delivery receives more bandwidth than fetching,
while pushing continues to support future content
availability. Temporary load increases in $C_0$
and the backbone despite stable hit rates indicate
that routing and traffic distribution also affect
congestion. At convergence, $C_0$ and $C_1$
operate below their peak link capacities, while
$C_2$ remains uncongested. However, the backbone
continues to experience excess offered load due
to shared-link contention.
These results highlight how $\mathbf{P4}$ adapts
bandwidth allocation to content availability,
while network congestion also depends on content
sourcing and routing decisions.

\begin{figure*}[t] \centering \subfloat[Reward.]{\includegraphics[width=0.32\textwidth]{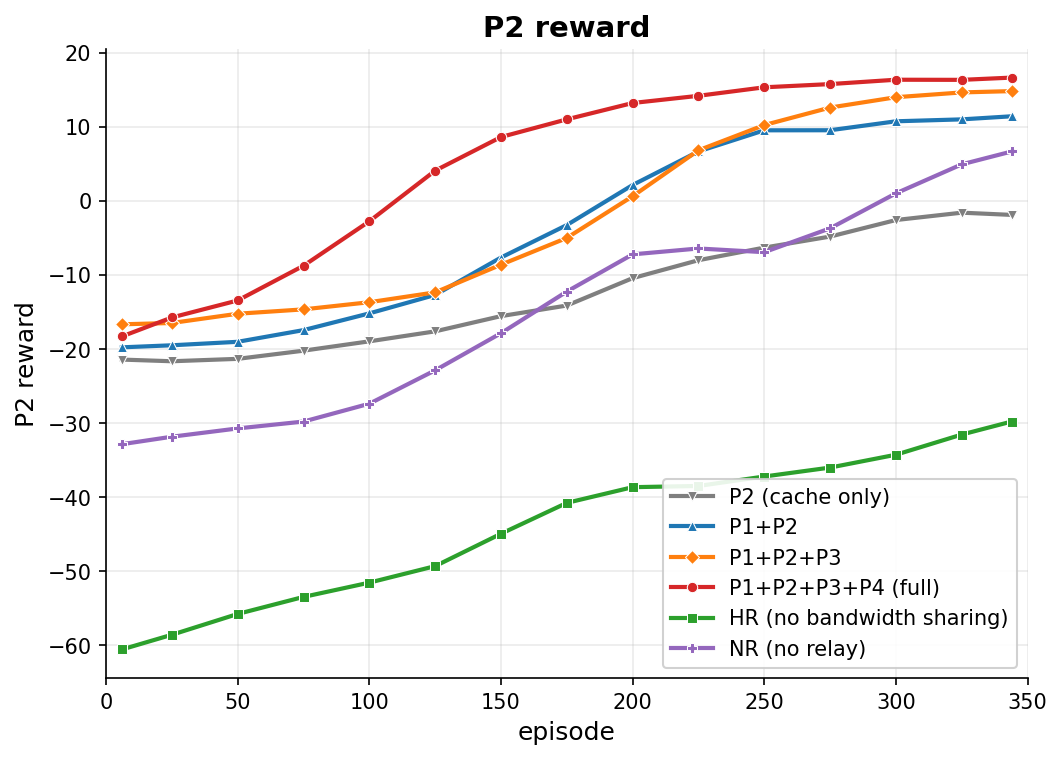}\label{fig:sys_reward}} \hfill \subfloat[Edge-assisted hit rate.]{\includegraphics[width=0.32\textwidth]{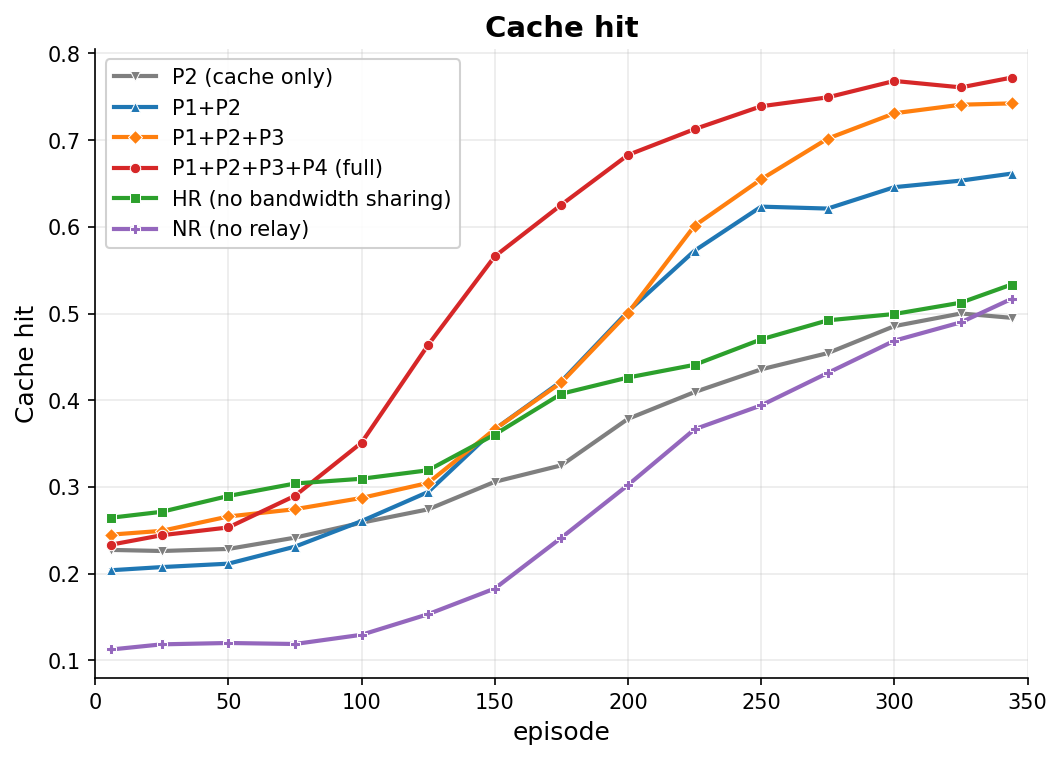}\label{fig:sys_hit}} \hfill \subfloat[QoE.]{\includegraphics[width=0.32\textwidth]{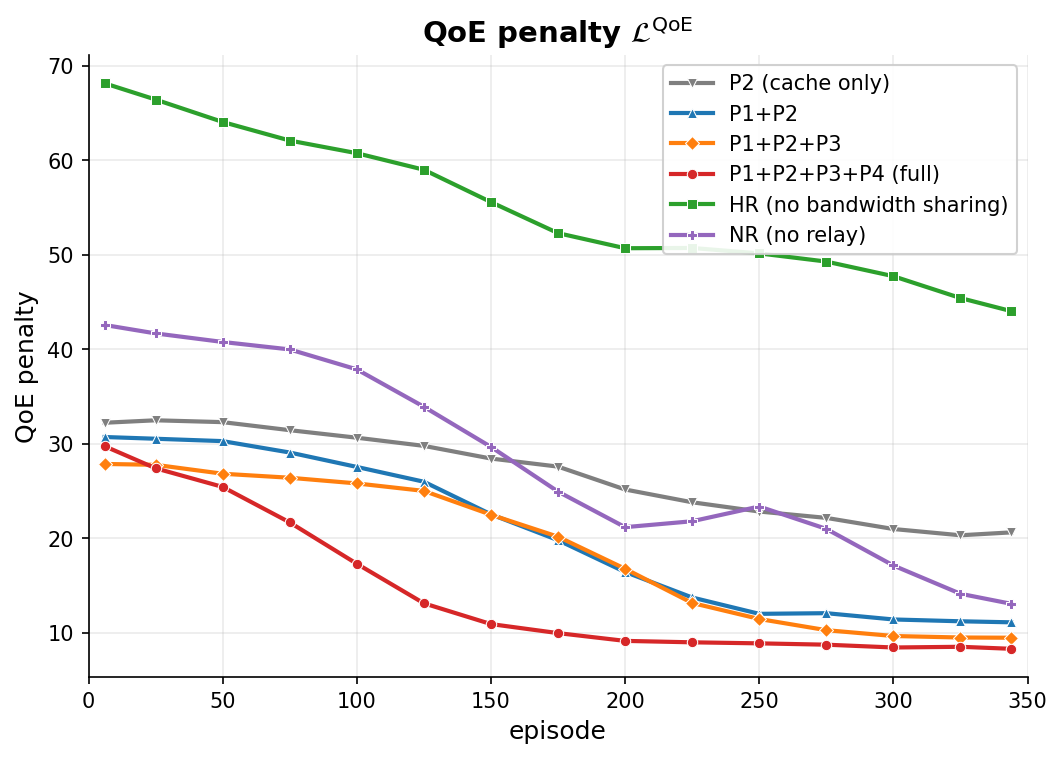}\label{fig:sys_qoe}} \caption{System-level learning curves.} \label{fig:sys_curves} \end{figure*}

\begin{figure}[t]
    \centering
    \includegraphics[width=\linewidth]{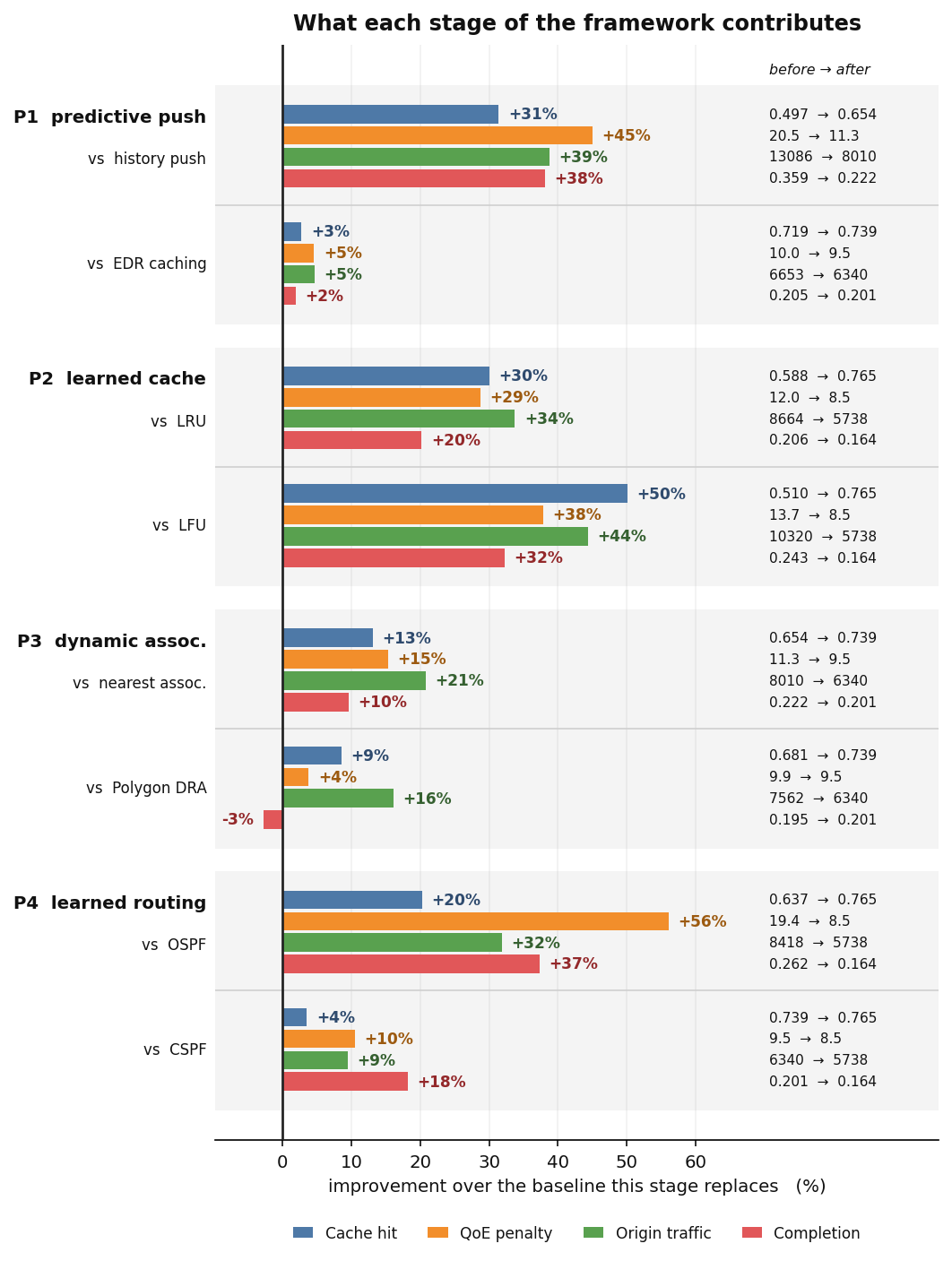}
    \caption{Framework gain vs. baselines.}
    \label{fig:frame_gain}
\end{figure}


\begin{figure*}[t] \centering \subfloat[Decomposition of the converged QoE penalty in
    \eqref{eq:qoe_epoch_total}; lower values are better.]{\includegraphics[width=0.32\textwidth]{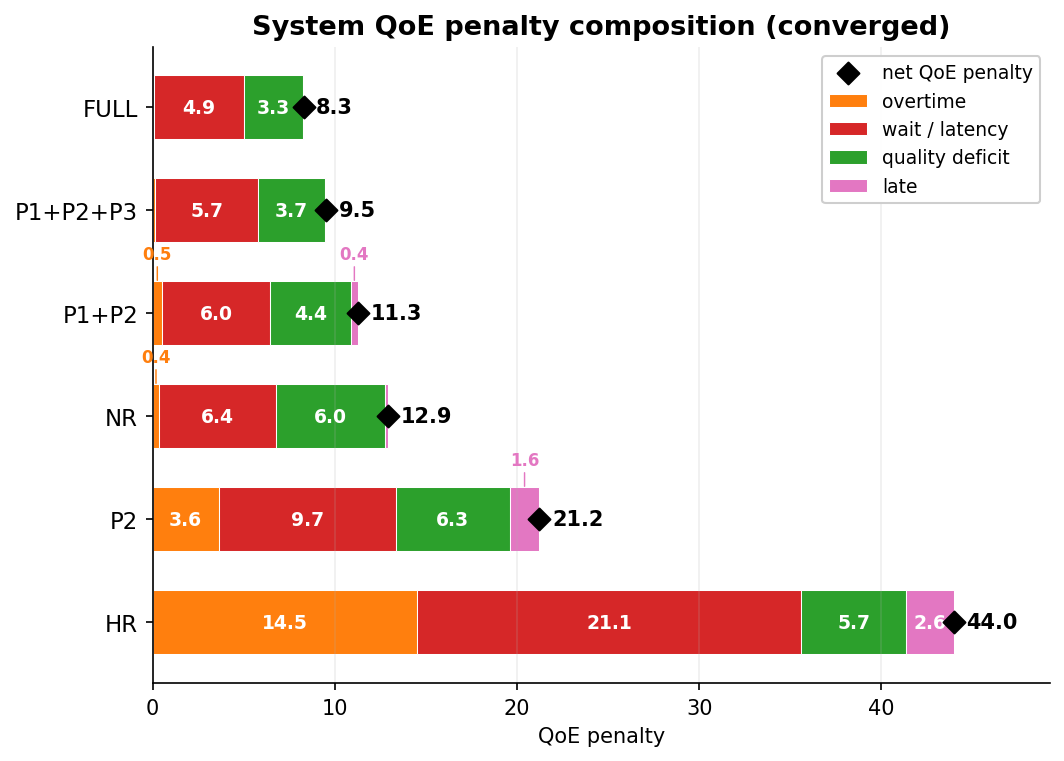}\label{fig:sys_qoe_decomp}} \hfill \subfloat[Evolution of the learned bandwidth shares with the cache hit rate. Color indicates training progress.]{\includegraphics[width=0.32\textwidth]{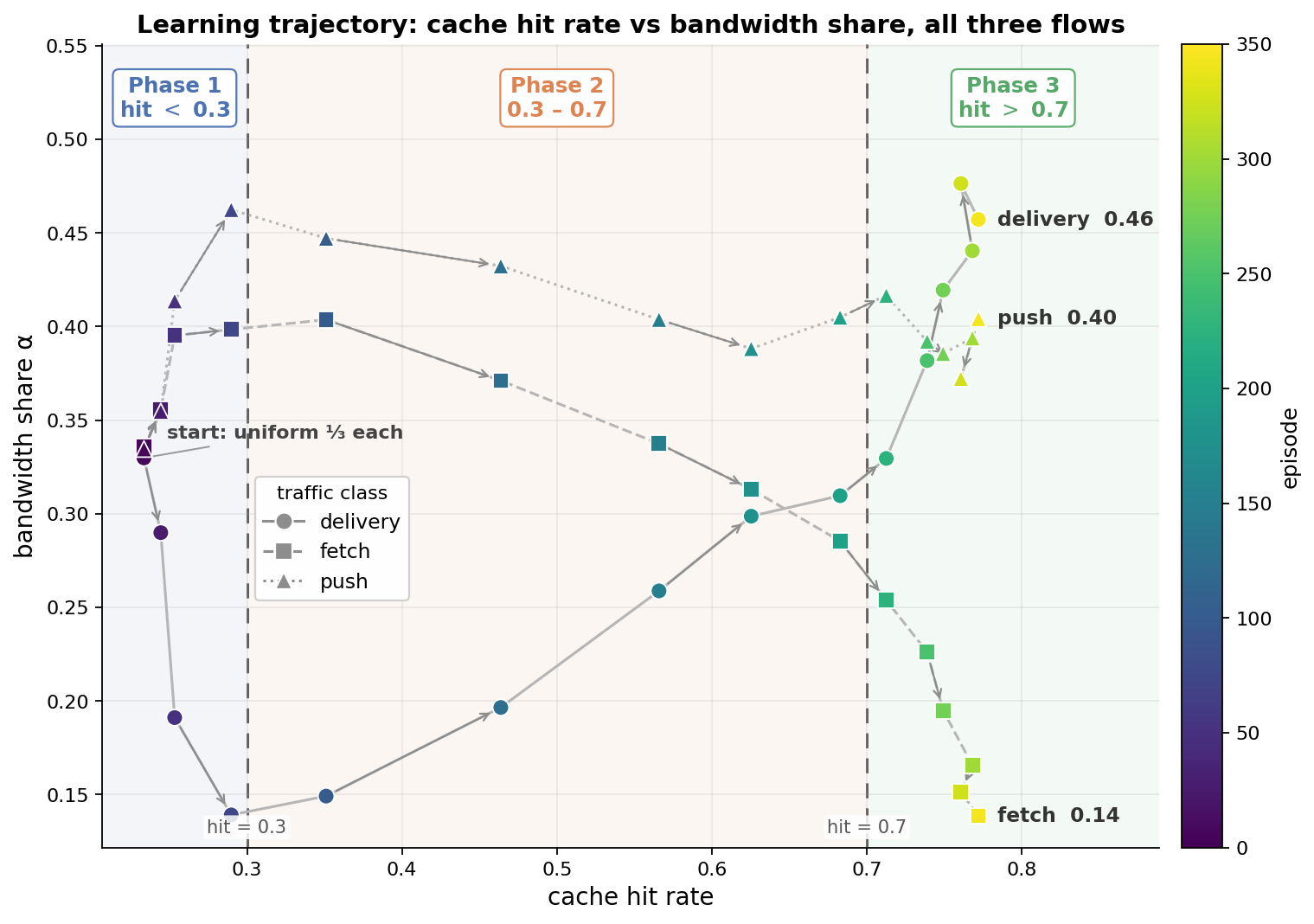}\label{fig:bw_trajectory}} \hfill \subfloat[Peak offered load $\Psi_r$ in each controller group during training.]{\includegraphics[width=0.32\textwidth]{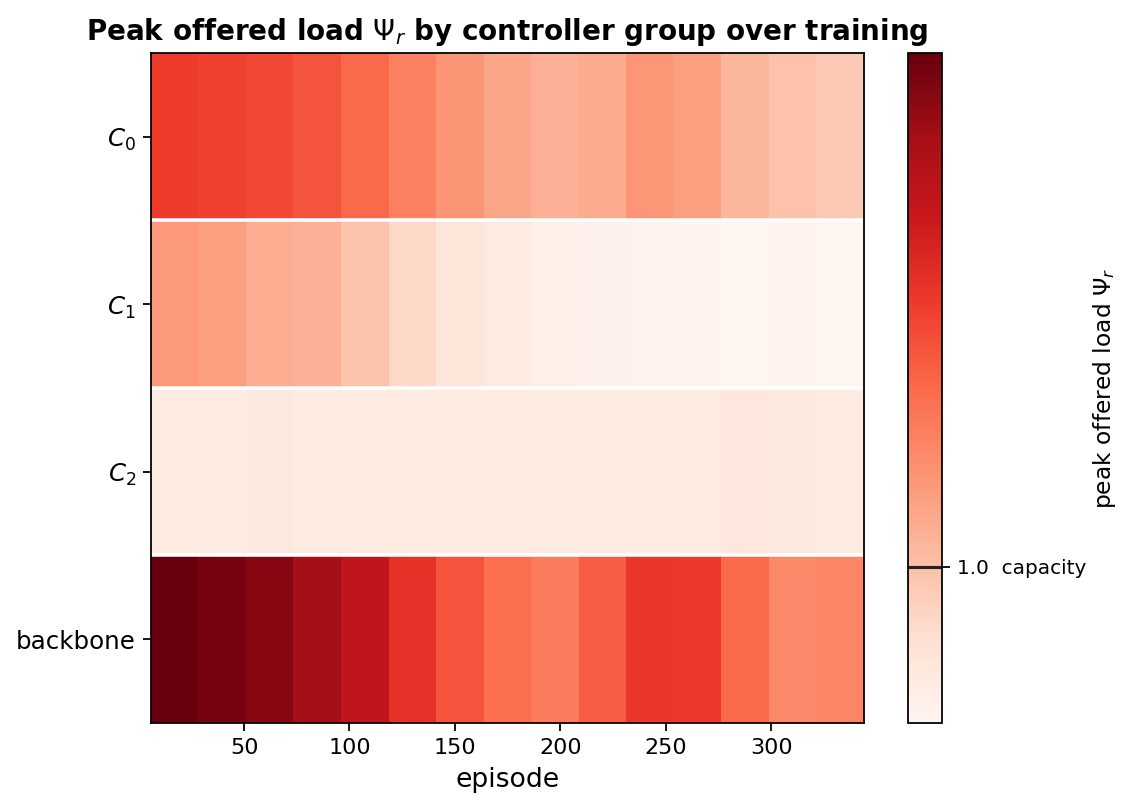}\label{fig:util_heatmap}} \caption{System-level converged performance and congestion.} \label{fig:converged_performance} \end{figure*}

\begin{table}[t]
\centering
\caption{Converged performance in each community.}
\label{tab:percomm}
\renewcommand{\arraystretch}{1.15}
\scriptsize
\setlength{\tabcolsep}{2.5pt}
\begin{tabular}{@{}lccccccc@{}}
\hline
\textbf{Arm} & \textbf{Rew.} & \textbf{Hit} & \textbf{QoE} &
\textbf{Org.} & \textbf{Org./u} & \textbf{Compl.} & \textbf{DQS}\\
 & $\uparrow$ & $\uparrow$ & $\downarrow$ & (MB)$\downarrow$ &
(MB)$\downarrow$ & (s)$\downarrow$ & $\uparrow$\\
\hline
\multicolumn{8}{@{}l}{\textbf{$C_0$} --- $0.4\times$ resources, skew $2.5$, $66.7$ active users}\\
\hline
P2       & $-3.8$ & $0.420$ & $17.52$ & $110.6$ & $1.66$ & $0.303$ & $0.261$\\
P1P2     & $6.1$  & $0.575$ & $12.72$ & $72.1$  & $1.08$ & $0.175$ & $0.341$\\
P1P2P3   & $12.2$ & $0.647$ & $10.98$ & $56.8$  & $0.85$ & $0.171$ & $0.487$\\
P1P2P3P4 & $\mathbf{13.4}$ & $\mathbf{0.661}$ & $\mathbf{9.88}$ &
$\mathbf{53.9}$ & $\mathbf{0.81}$ & $\mathbf{0.140}$ & $\mathbf{0.509}$\\
HR       & $-29.1$ & $0.400$ & $32.83$ & $114.7$ & $1.72$ & $0.737$ & $0.238$\\
NR       & $-0.8$  & $0.187$ & $15.63$ & $128.2$ & $1.92$ & $0.206$ & $0.170$\\
\hline
\multicolumn{8}{@{}l}{\textbf{$C_1$} --- $1.0\times$ resources, skew $1.2$, $73.3$ active users}\\
\hline
P2       & $-3.2$ & $0.448$ & $16.37$ & $183.1$ & $2.50$ & $0.286$ & $0.320$\\
P1P2     & $12.8$ & $0.626$ & $11.51$ & $106.6$ & $1.45$ & $0.175$ & $0.452$\\
P1P2P3   & $16.4$ & $0.709$ & $9.50$  & $73.9$  & $1.01$ &
$\mathbf{0.166}$ & $0.609$\\
P1P2P3P4 & $\mathbf{16.9}$ & $\mathbf{0.723}$ & $\mathbf{9.47}$ &
$\mathbf{70.1}$ & $\mathbf{0.96}$ & $0.168$ & $\mathbf{0.622}$\\
HR       & $-34.3$ & $0.467$ & $31.58$ & $137.4$ & $1.87$ & $0.735$ & $0.336$\\
NR       & $6.2$   & $0.407$ & $13.71$ & $167.0$ & $2.28$ & $0.218$ & $0.377$\\
\hline
\multicolumn{8}{@{}l}{\textbf{$C_2$} --- $2.5\times$ resources, skew $0.6$, $50.0$ active users}\\
\hline
P2       & $2.0$  & $0.532$ & $16.01$ & $140.5$ & $2.81$ & $0.327$ & $0.464$\\
P1P2     & $16.0$ & $0.693$ & $11.19$ & $77.7$  & $1.55$ & $0.222$ & $0.609$\\
P1P2P3   & $17.2$ & $0.750$ & $9.62$  & $71.2$  & $1.42$ & $0.198$ & $0.684$\\
P1P2P3P4 & $\mathbf{19.3}$ & $\mathbf{0.764}$ & $\mathbf{8.22}$ &
$\mathbf{67.5}$ & $\mathbf{1.35}$ & $\mathbf{0.155}$ & $\mathbf{0.699}$\\
HR       & $-34.2$ & $0.509$ & $31.54$ & $133.6$ & $2.67$ & $0.758$ & $0.423$\\
NR       & $12.3$  & $0.653$ & $10.29$ & $105.8$ & $2.12$ & $0.196$ & $0.626$\\
\hline
\end{tabular}
\end{table}

\subsection{Part~II: Distributed Lifelong Learning}
\label{subsec:part2}



\begin{figure*}[t]
    \centering
    \includegraphics[width=\linewidth]{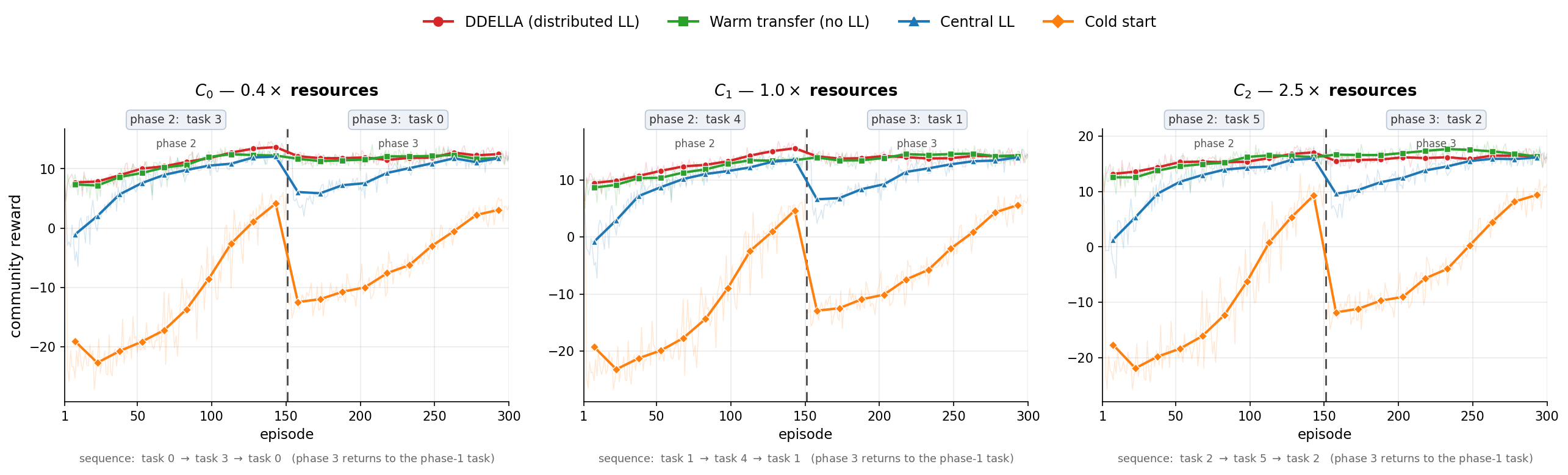}
     \caption{Community-level reward in Phase~2, a new task environment, and Phase~3, where the old
    one returns; Phase~1 is pretraining and is not shown. Each community runs its own task sequence
    ($C_0$: $0\!\rightarrow\!3\!\rightarrow\!0$;
     $C_1$: $1\!\rightarrow\!4\!\rightarrow\!1$;
     $C_2$: $2\!\rightarrow\!5\!\rightarrow\!2$).}
    \label{fig:ll_comm_reward}
\end{figure*}



This part evaluates knowledge transfer, adaptation to
unseen workloads, retention of previously learned tasks,
and the associated learning overhead.
We retain the routing and bandwidth allocation policies
of $\mathbf{P4}$ learned in Part~I, while continuously
adapting the caching and computation policies of
$\mathbf{P2}$. Therefore, performance differences
primarily reflect the lifelong learning mechanisms.


\subsubsection{Task Sequence}
\label{subsubsec:ll_seq}

Each task is characterized by its content catalog,
Zipf popularity exponent, and user request rate.
We consider three phases of $150$ episodes each.
During \emph{Phase~1}, communities $C_0$, $C_1$,
and $C_2$ are pretrained on tasks $0$, $1$, and $2$,
respectively, with (Zipf exponent, request rate)
pairs $(2.5,1.00)$, $(1.2,0.55)$, and $(0.6,0.25)$.
This phase establishes the initial policies and
previously learned knowledge and is omitted from
the result figures.

During \emph{Phase~2}, the communities encounter
unseen tasks $3$, $4$, and $5$, with corresponding
pairs $(1.2,0.55)$, $(0.6,0.25)$, and $(2.5,1.00)$.
In \emph{Phase~3}, the original tasks and their
content catalogs return, allowing us to assess
knowledge retention and recovery.
Thus, the task sequences are
$0\rightarrow3\rightarrow0$,
$1\rightarrow4\rightarrow1$, and
$2\rightarrow5\rightarrow2$ for
$C_0$, $C_1$, and $C_2$, respectively.
The figures reset the episode index after pretraining,
so Phases~2 and 3 correspond to episodes
$1$--$150$ and $151$--$300$.

Community resource capacities remain unchanged.
At each task transition, the content catalog is
replaced, invalidating cached objects and ensuring
identical initial cache conditions across methods.
Since workload characteristics are reassigned
among differently provisioned communities,
performance comparisons are made within each phase.

\subsubsection{Compared Methods}
\label{subsubsec:ll_arms}

We compare four methods under identical task
sequences, random seeds, and fixed $\mathbf{P4}$
policies. \emph{DDELLA} maintains edge-specific
knowledge bases with intra-community consensus,
using basis width $K=6$, coupling coefficient
$\lambda_c=0.2$, one consensus round, and policy
blending factor $\alpha=0.4$.
\emph{Central LL} uses a single globally shared
knowledge base instead of separate edge bases.
\emph{Warm Transfer} initializes each new task
from the most recently learned local policy,
without knowledge-base factorization or sharing.
\emph{Cold Start} reinitializes the $\mathbf{P2}$
policy at each task transition and serves as
the no-transfer baseline.

\subsubsection{Results and Performance Analysis}
\label{subsubsec:ll_results}

Fig.~\ref{fig:ll_comm_reward} compares the community
rewards during adaptation to unseen tasks in
Phase~2 and recovery of pretrained tasks in
Phase~3. DDELLA and Warm Transfer adapt rapidly
to unseen workloads, whereas Central LL requires
more adaptation and Cold Start converges substantially
more slowly. When the pretrained tasks return,
DDELLA and Warm Transfer experience relatively
small temporary performance drops, while Central LL
exhibits larger degradation across all communities.
Cold Start must relearn the policies after the
transition. These differences show that preserving
previously acquired knowledge improves adaptation
and recovery, rather than merely the final reward.

The larger performance drops of Central LL are
consistent with interference among heterogeneous
workloads represented by a single global knowledge
base. Updates from communities with different demand
characteristics may favor different policy parameters,
limiting the ability of one shared representation
to accommodate all tasks. DDELLA instead maintains
local knowledge bases while sharing information
among related edges within each community.
This structure allows local adaptation without
requiring all communities to use an identical
knowledge representation.

\begin{figure*}[!t]
    \centering
    \begin{minipage}[t]{0.59\textwidth}
        \centering
        \includegraphics[width=\linewidth]{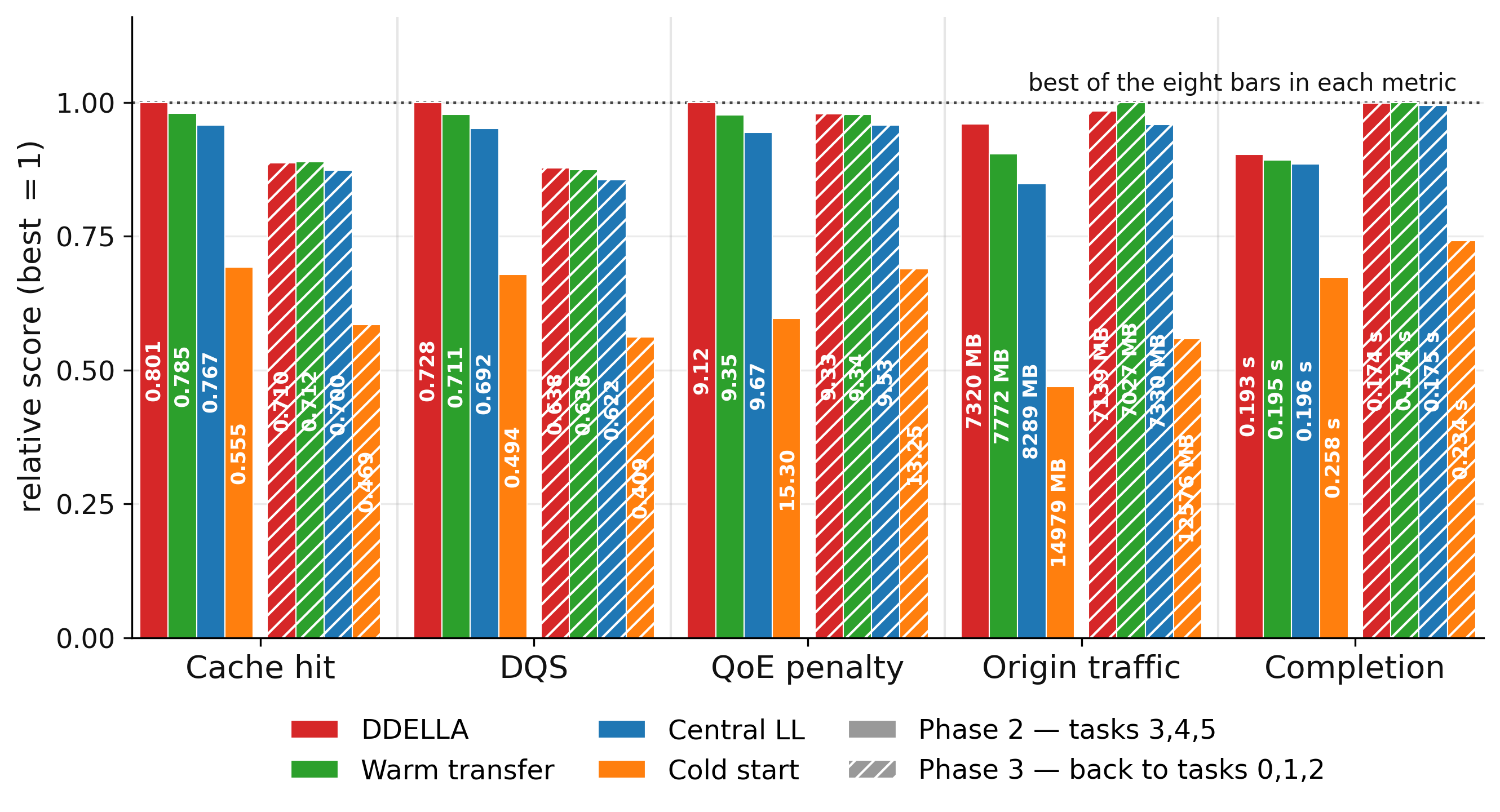}
        \caption{Converged system performance in each phase.}
        \label{fig:ll_converged}
    \end{minipage}
    \hfill
    \begin{minipage}[t]{0.37\textwidth}
        \centering
        \includegraphics[width=\linewidth]{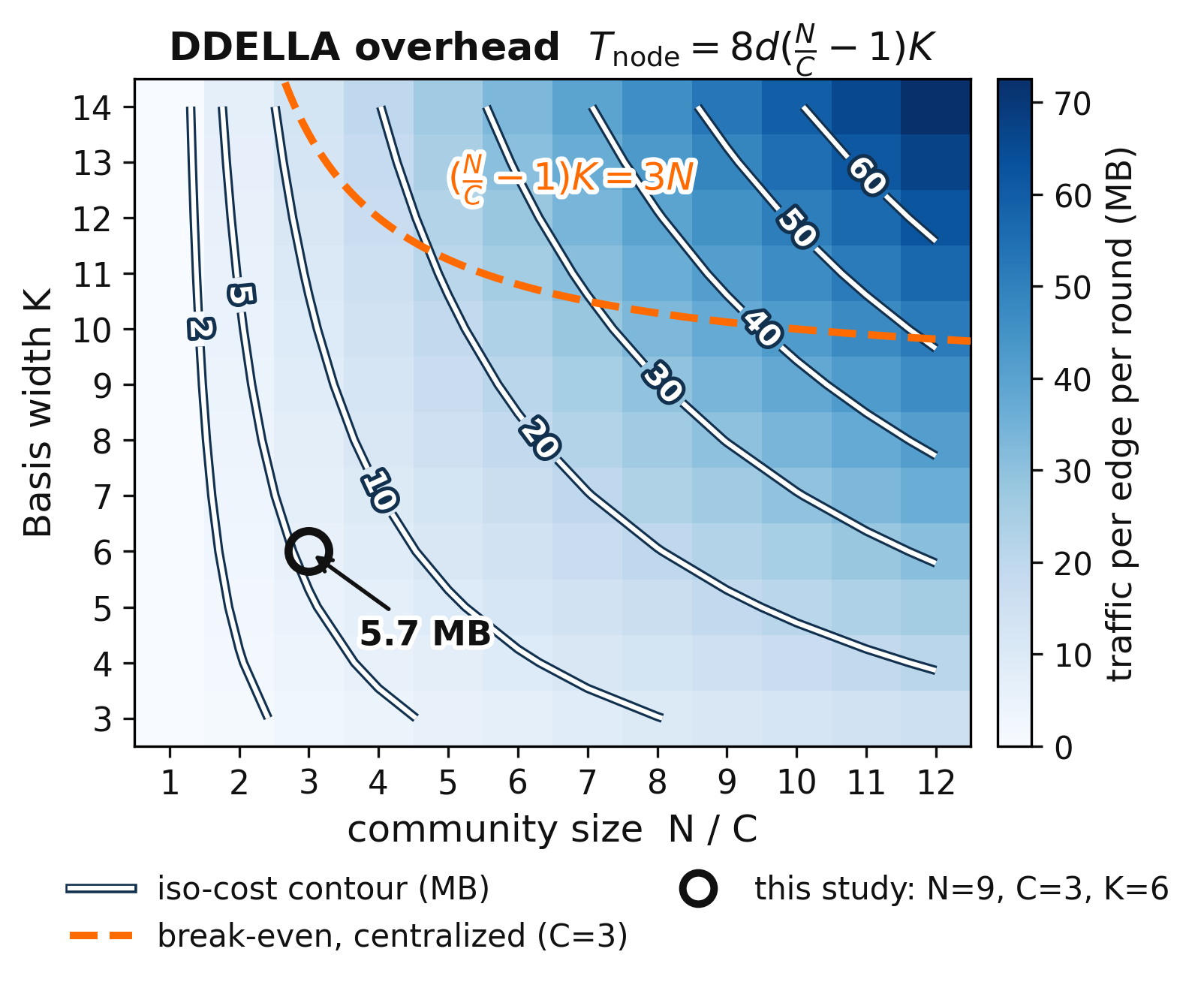}
        \caption{DDELLA communication overhead as a function of $N$, $C$, and $K$.}
        \label{fig:traffic_plane}
    \end{minipage}
\end{figure*}

Fig.~\ref{fig:ll_converged} reports the performance
achieved during the two evaluation phases.
In Phase~2, DDELLA achieves the best results
across all evaluated metrics, with an edge-assisted
hit rate of $0.801$, DQS of $0.728$, QoE penalty
of $9.12$, origin traffic of $7{,}320$~MB,
and completion time of $0.193$~s.
Warm Transfer ranks second, followed by Central LL,
while Cold Start performs worst.
These results indicate that DDELLA provides
effective adaptation to unseen workloads beyond
direct policy initialization.

When the pretrained tasks return in Phase~3,
DDELLA and Warm Transfer achieve nearly identical
performance. Warm Transfer obtains a slightly
higher hit rate ($0.712$ versus $0.710$) and
lower origin traffic, whereas DDELLA achieves
a marginally higher DQS ($0.638$ versus $0.636$)
and lower QoE penalty ($9.33$ versus $9.34$).
Both achieve a completion time of $0.174$~s.
Central LL remains behind both methods,
with a hit rate of $0.700$, DQS of $0.622$,
and QoE penalty of $9.53$, while Cold Start
again performs worst. Thus, DDELLA's strongest
benefit is observed during adaptation to unseen
tasks, while its recovery performance remains
comparable to Warm Transfer.

The distinction between DDELLA and Warm Transfer
lies in how previously acquired knowledge is
represented and reused. Warm Transfer carries
forward the latest local policy
$\boldsymbol{\theta}_i\in\mathbb{R}^{d}$,
which provides a useful initialization but does
not explicitly preserve knowledge from multiple
tasks or enable sharing among edges.
DDELLA instead maintains a reusable knowledge
basis $\mathbf{L}_i\in\mathbb{R}^{d\times K}$
and task-specific codes
$\mathbf{s}_{i,m}\in\mathbb{R}^{K}$.
After a task switch, reconstructed knowledge
from the basis guides the locally adapted policy,
while intra-community basis consensus supports
knowledge reuse across related edges.
This mechanism provides greater flexibility
for adaptation, at the cost of additional
knowledge-base storage and communication.

We further investigate the sensitivity of DDELLA's
adaptation performance to the knowledge-basis width $K$
and policy blending factor $\alpha$. The results, detailed
in Section~S-VI of the Supplementary Material, show that
$K=6$ and $\alpha=0.4$ achieve near-best performance,
with diminishing gains from larger knowledge bases.
At $K=6$, storing the knowledge basis and sufficient
statistics requires approximately $22.6$~MB per edge.

Fig.~\ref{fig:traffic_plane} illustrates the scalability
of DDELLA knowledge sharing. For fixed $K$, per-edge
communication depends on community size $N/C$ rather
than the total number of edges $N$, remaining constant
as the network expands with fixed community size.
For $N=9$, $C=3$, and $K=6$, DDELLA receives
$5.7$~MB per edge per consensus round, or $11.3$~MB
counting both transmitted and received traffic.
In comparison, Central LL requires $1.41$~MB per
edge but concentrates $12.7$~MB at the central server.
Thus, DDELLA incurs higher aggregate communication
but distributes knowledge exchanges among community
neighbors instead of relying on a central server.
Moreover, consensus occurs once per policy-optimization
batch rather than at every network control step,
incurring overhead at the slower learning timescale.
A detailed storage and communication analysis, including
the bidirectional break-even condition, is provided
in Section~S-IV of the Supplementary Material.

\section{Conclusion and Future Work}
\label{sec:conclusion}

This paper presented ImCDN, a cooperative framework
for tiled $360^\circ$ video delivery across heterogeneous
edge communities and a shared multi-hop network.
Its content-to-flow formulation couples FoV-aware content
pre-distribution, edge caching and computation,
request association, and network delivery.
A hybrid solution combines direct optimization
of pushing and association with multi-agent learning
for caching, computation, routing, and bandwidth allocation.
To address changing workloads, DDELLA combines
reusable edge-specific knowledge bases, task
representations, and intra-community knowledge sharing
with local policy adaptation. Its row-wise updates
simplify knowledge-base optimization.
DDELLA achieved the best adaptation performance on unseen
tasks and remained competitive with Warm Transfer when
previous tasks returned, at higher storage and communication
costs. Simulations using real head-tracking traces showed
that ImCDN reduced origin traffic by $51\%$--$62\%$
relative to the caching-only baseline. Predictive pushing
reduced the QoE penalty by $45\%$, while adaptive routing
and bandwidth allocation reduced completion time by $18\%$
compared with their respective baselines.
Future work will investigate lifelong adaptation of network
control, adaptive community formation, and asynchronous
knowledge sharing to reduce coordination overhead.

\bibliographystyle{ieeetr}
\bibliography{Ning.bib}

@ARTICLE{11396413,
  author={Wang, Ning and Wu, Yinxuan and Lorenzo, Beatriz and Samarakoon, Sumudu and Liu, Bing},
  journal={IEEE Trans. on Mobile Computing}, 
  title={Deep Lifelong Learning for Adaptive Semantic-Aware Content Reuse in UAV-Assisted Metaverse}, 
  year={2026},
  volume={},
  number={},
  pages={1-17},
  doi={10.1109/TMC.2026.3664868}}

@article{LI2025111461,
title = {Coffee: Cost-effective edge caching for live 360 degree video streaming},
journal = {Computer Networks},
volume = {269},
pages = {111461},
year = {2025},
issn = {1389-1286},
doi = {https://doi.org/10.1016/j.comnet.2025.111461},
url = {https://www.sciencedirect.com/science/article/pii/S1389128625004281},
author = {Chen Li and Tingwei Ye and Tongyu Zong and Liyang Sun and Houwei Cao and Yong Liu}
}

@INPROCEEDINGS{10733652,
  author={Xu, Siya and Fu, Qimeng and Li, Wenjing and Yu, Peng and Yang, Yang and Bai, Long},
  booktitle={2024 IEEE Symposium on Computers and Communications (ISCC)}, 
  title={Cloud-edge-terminal Collaborative Proactive Caching and Differentiated Delivery of Heterogeneous Content for AR in Metaverse}, 
  year={2024},
  volume={},
  number={},
  pages={1-6},
  doi={10.1109/ISCC61673.2024.10733652}}

@ARTICLE{10884929,

  author={Hu, Zhaoming and Fang, Chao and Wang, Zhuwei and Chen, Jining and Tseng, Shu-Ming and Dong, Mianxiong},

  journal={IEEE Transactions on Network Science and Engineering}, 

  title={Joint Content Caching and Request Routing for User-Centric Many-Objective Metaverse Services}, 

  year={2025},

  volume={12},

  number={3},

  pages={1911-1925},

  doi={10.1109/TNSE.2025.3541746}}

@article{yu2022surprising,
  title={The surprising effectiveness of ppo in cooperative multi-agent games},
  author={Yu, Chao and Velu, Akash and Vinitsky, Eugene and Gao, Jiaxuan and Wang, Yu and Bayen, Alexandre and Wu, Yi},
  journal={Advances in neural information processing systems},
  volume={35},
  pages={24611--24624},
  year={2022}
}

@inproceedings{corbillon2017viewport,
  author    = {Corbillon, Xavier and De Simone, Francesca and Simon, Gwendal},
  title     = {Viewport-adaptive Navigable 360-degree Video Delivery},
  booktitle = {IEEE INFOCOM 2017 - IEEE Conference on Computer Communications},
  year      = {2017},
  pages     = {1--9},
  publisher = {IEEE},
  doi       = {10.1109/INFOCOM.2017.8057062}
}

@book{kurose2021topdown,
  title     = {Computer Networking: A Top-Down Approach},
  author    = {James F. Kurose and Keith W. Ross},
  edition   = {8th},
  publisher = {Pearson},
  year      = {2021}
}

@misc{360vidstr_dataset_github_2021,
  author       = {{360VidStr}},
  title        = {{A-large-dataset-of-360-video-user-behaviour}},
  year         = {2021},
  howpublished = {\url{https://github.com/360VidStr/A-large-dataset-of-360-video-user-behaviour}},
  note         = {GitHub repository. Accessed: 2026-03-03}
}

@inproceedings{xie2017360probdash,
  author    = {Xie, Lan and Xu, Zhimin and Ban, Yixuan and Zhang, Xinggong and Guo, Zongming},
  title     = {360{P}rob{DASH}: Improving Quality of Experience in 360 Video Streaming},
  booktitle = {Proc. ACM Multimedia (MM)},
  pages     = {394--402},
  year      = {2017},
  doi       = {10.1145/3123266.3123291}
}

@inproceedings{xu2018gaze,
  author    = {Xu, Mai and Li, Chen and Liu, Yufei and Deng, Xin and Lu, Jiaming},
  title     = {A Subjective Visual Quality Assessment Method of Panoramic Videos},
  booktitle = {Proc. IEEE Int. Conf. Multimedia Expo (ICME)},
  pages     = {1--6},
  year      = {2018},
  doi       = {10.1109/ICME.2018.8486607}
}

@inproceedings{qian2018flare,
  author    = {Qian, Feng and Ji, Lusheng and Han, Bo and Gopalakrishnan, Vijay},
  title     = {Optimizing 360 Video Delivery over Cellular Networks},
  booktitle = {Proc. 5th ACM SIGCOMM Workshop All Things Cellular},
  pages     = {1--6},
  year      = {2016},
  doi       = {10.1145/2980055.2980056}
}

@article{maniotis2022tile,
  author  = {Maniotis, Pantelis and Bourtsoulatze, Eirina and Thomos, Nikolaos},
  title   = {Tile-Based Joint Caching and Delivery of 360$^\circ$ Videos in Heterogeneous Networks},
  journal = {IEEE Transactions on Multimedia},
  volume  = {22},
  number  = {9},
  pages   = {2382--2395},
  month   = sep,
  year    = {2020},
  doi     = {10.1109/TMM.2019.2957993}
}

@article{pang2022towards,
  author  = {Pang, Guansong and Hu, Han and Hao, Yixue and Li, Heng and Leung, Victor C. M.},
  title   = {Towards Intelligent Edge Caching: A Comprehensive Survey on Frameworks, Challenges, and Solutions},
  journal = {IEEE Commun. Surv. Tutorials},
  volume  = {24},
  number  = {2},
  pages   = {1072--1105},
  year    = {2022},
  doi     = {10.1109/COMST.2022.3153876}
}

@article{Sadeghi2019DRL_CDN,
  author   = {Sadeghi, Alireza and Wang, Gang and Giannakis, Georgios B.},
  title    = {Deep Reinforcement Learning for Adaptive Caching in Hierarchical Content Delivery Networks},
  journal  = {IEEE Trans. Cogn. Commun. Netw.},
  year     = {2019},
  volume   = {5},
  number   = {4},
  pages    = {1024--1036},
  doi      = {10.1109/TCCN.2019.2936193},
}

@inproceedings{chopra2021parima,
  author    = {Lovish Chopra and Sarthak Chakraborty and Abhijit Mondal and Sandip Chakraborty},
  title     = {PARIMA: Viewport Adaptive 360-Degree Video Streaming},
  booktitle = {Proceedings of The Web Conference 2021},
  series    = {WWW '21},
  pages     = {2379--2391},
  year      = {2021},
  doi       = {10.1145/3442381.3450070}
}

@inproceedings{yin2015control,
  author    = {Xiaoqi Yin and Vyas Sekar and Bruno Sinopoli},
  title     = {A Control-Theoretic Approach for Dynamic Adaptive Video Streaming over HTTP},
  booktitle = {Proceedings of the ACM Conference on Special Interest Group on Data Communication},
  series    = {SIGCOMM '15},
  pages     = {325--338},
  year      = {2015},
  doi       = {10.1145/2785956.2787486}
}

@ARTICLE{9069299,
  author={Hou, Xueshi and Dey, Sujit and Zhang, Jianzhong and Budagavi, Madhukar},
  journal={IEEE Transactions on Multimedia}, 
  title={Predictive Adaptive Streaming to Enable Mobile 360-Degree and VR Experiences}, 
  year={2021},
  volume={23},
  number={},
  pages={716-731},
  doi={10.1109/TMM.2020.2987693}}

@ARTICLE{10716548,
  author={Aydin, Ahmet Gunhan and Vikalo, Haris},
  journal={IEEE Networking Letters}, 
  title={Viewport Prediction via Adaptive Edge Offloading}, 
  year={2025},
  volume={7},
  number={1},
  pages={21-25},
  doi={10.1109/LNET.2024.3480149}}

@ARTICLE{11417929,
  author={Mahmoud, Moatasim and Rizou, Stamatia and Panayides, Andreas S. and Kantartzis, Nikolaos V. and Karagiannidis, George K. and Lazaridis, Pavlos I. and Zaharis, Zaharias D.},
  journal={IEEE Transactions on Multimedia}, 
  title={Modeling User Perception for Multi-Quality Tile-Based 360° Video Streaming}, 
  year={2026},
  volume={28},
  number={},
  pages={5603-5616},
  doi={10.1109/TMM.2026.3668490}}

@ARTICLE{10090453,
  author={Jin, Yili and Liu, Junhua and Wang, Fangxin and Cui, Shuguang},
  journal={IEEE Internet of Things Journal}, 
  title={Ebublio: Edge-Assisted Multiuser 360° Video Streaming}, 
  year={2023},
  volume={10},
  number={17},
  pages={15408-15419},
  doi={10.1109/JIOT.2023.3263885}}

@ARTICLE{11021227,
  author={Gao, Chuyang and Braun, Torsten},
  journal={IEEE Journal on Selected Areas in Communications}, 
  title={Dual-Engine Intelligent Caching: A Joint Optimization Framework for 360° Mobile VR Video Edge Caching}, 
  year={2025},
  volume={43},
  number={10},
  pages={3532-3547},
  doi={10.1109/JSAC.2025.3574596}}

@ARTICLE{10740493,
  author={Wei, Yannan and Ye, Qiang and Qu, Kaige and Zhuang, Weihua and Shen, Xuemin},
  journal={IEEE Transactions on Networking}, 
  title={Customized Transmission Protocol for Tile-Based 360° VR Video Streaming Over Core Network Slices}, 
  year={2025},
  volume={33},
  number={1},
  pages={340-354},
  doi={10.1109/TNET.2024.3485583}}

@ARTICLE{10620401,
  author={Zhou, Mengying and Guo, Tiancheng and Chen, Yang and Li, Yupeng and Niu, Meng and Wang, Xin and Hui, Pan},
  journal={IEEE/ACM Transactions on Networking}, 
  title={Polygon: A QUIC-Based CDN Server Selection System Supporting Multiple Resource Demands}, 
  year={2024},
  volume={32},
  number={6},
  pages={4585-4599},
  doi={10.1109/TNET.2024.3425227}}

@inproceedings{ourconf,
  author    = {N. Wang and X. Liu and B. Lorenzo and S. Samarakoon},
  title     = {{ImCDN}: An Immersive Content Delivery Network for Cooperative Tile-Level 360$^\circ$ Video Streaming},
  booktitle = {Proc. IEEE 104th Vehicular Technology Conference (VTC-Fall)},
  address   = {Boston, MA, USA},
  year      = {2026}
}

@article{chilukuri2021recce,
  author  = {Chilukuri, Shanti and Pesch, Dirk},
  title   = {{RECCE}: Deep Reinforcement Learning for Joint Routing and
             Scheduling in Time-Constrained Wireless Networks},
  journal = {IEEE Access},
  volume  = {9},
  pages   = {132053--132063},
  year    = {2021},
  doi     = {10.1109/ACCESS.2021.3114967}
}

@article{xiao2022transcoding,
  author  = {Xiao, Han and Xu, Changqiao and Feng, Zichen and Ding, Renjie
             and Yang, Shujie and Zhong, Lujie and Liang, Jie
             and Muntean, Gabriel-Miro},
  title   = {A Transcoding-Enabled 360-Degree {VR} Video Caching and
             Delivery Framework for Edge-Enhanced Next-Generation
             Wireless Networks},
  journal = {IEEE Journal on Selected Areas in Communications},
  year    = {2022},
  volume  = {40},
  number  = {5},
  pages   = {1615--1631},
  doi     = {10.1109/JSAC.2022.3145813}
}

@inproceedings{ruvolo2013ella,
  author    = {Ruvolo, Paul and Eaton, Eric},
  title     = {{ELLA}: An Efficient Lifelong Learning Algorithm},
  booktitle = {Proceedings of the 30th International Conference on Machine Learning},
  series    = {Proceedings of Machine Learning Research},
  volume    = {28},
  number    = {1},
  pages     = {507--515},
  year      = {2013},
  publisher = {PMLR},
  url       = {https://proceedings.mlr.press/v28/ruvolo13.html}
}

@inproceedings{ammar2014pgella,
  author    = {Ammar, Haitham Bou and Eaton, Eric and Ruvolo, Paul and Taylor, Matthew},
  title     = {Online Multi-Task Learning for Policy Gradient Methods},
  booktitle = {Proceedings of the 31st International Conference on Machine Learning},
  series    = {Proceedings of Machine Learning Research},
  volume    = {32},
  number    = {2},
  pages     = {1206--1214},
  year      = {2014},
  publisher = {PMLR},
  url       = {https://proceedings.mlr.press/v32/ammar14.html}
}

@article{zhan2017scalable,
  author  = {Zhan, Yusen and Ammar, Haitham Bou and Taylor, Matthew E.},
  title   = {Scalable Lifelong Reinforcement Learning},
  journal = {Pattern Recognition},
  volume  = {72},
  pages   = {407--418},
  year    = {2017},
  doi     = {10.1016/j.patcog.2017.07.031}
}

@inproceedings{rostami2018colla,
  author    = {Rostami, Mohammad and Kolouri, Soheil and Kim, Kyungnam and Eaton, Eric},
  title     = {Multi-Agent Distributed Lifelong Learning for Collective Knowledge Acquisition},
  booktitle = {Proceedings of the 17th International Conference on Autonomous Agents and Multiagent Systems},
  pages     = {712--720},
  year      = {2018},
  publisher = {International Foundation for Autonomous Agents and Multiagent Systems},
  url       = {https://www.ifaamas.org/Proceedings/aamas2018/pdfs/p712.pdf}
}

\end{document}